\documentclass[11pt,a4paper]{article}
\usepackage{jheppub}
\usepackage[english]{babel}
\usepackage{amsmath,amssymb,amsfonts}
\usepackage{mathtools}
\usepackage{graphicx}
\usepackage{booktabs}
\usepackage[dvipsnames,x11names]{xcolor}

\makeatletter
\gdef\@fpheader{}
\makeatother

\title{The Higgs mass on the edge: the metastability bound near mass thresholds}

\author[a,b]{Patrick J. Fitzpatrick,}

\author[c]{Thomas Steingasser}

\affiliation[a]{Department of Physics \& Astronomy, University of New Hampshire, Durham, NH 03824, USA}
\affiliation[b]{Instituto de F\'isica, Universidad Nacional Aut\'onoma de M\'exico, A.P. 20-364, Ciudad de M\'exico 01000, M\'exico.}
\affiliation[c]{Departamento de F\'isica Te\'orica, Universidad Aut\'onoma de Madrid, and IFT-UAM/CSIC, Cantoblanco, 28049, Madrid, Spain}

\emailAdd{thomas.steingasser@uam.es}
\emailAdd{patrick.fitzpatrick@unh.edu}

\abstract{
The metastability of the electroweak vacuum imposes an upper bound on the Higgs mass. This bound plays a central role in several approaches to the hierarchy problem. We refine the derivation of this bound to account for field-independent contributions to the particle masses, which become particularly relevant for bounds close to the weak scale. In a simple extension of the Standard Model by a singlet Dirac fermion, we find that fermion threshold effects can lower the critical Higgs mass by more than an order of magnitude at one-loop order. In particular, we identify scenarios in which the bound lies below the mass of the fermion responsible for the instability. The precise magnitude of the strongest reductions is, however, particularly sensitive to higher-order corrections. We furthermore investigate the interplay of fermionic and bosonic mass thresholds, which can either strengthen or weaken the conventional metastability bound.
}

\begin{document}
\preprint{IFT-UAM/CSIC-26-206}
\maketitle

\section{Introduction}

The hierarchy problem remains one of the central challenges in model building beyond the Standard Model (SM). From an effective field theory (EFT) perspective, the smallness of the Higgs mass requires a conspiracy between the parameters of the SM's UV completion, whose individual contributions to the Higgs mass could be several orders of magnitude larger than its observed value. Remarkably, the values of the SM couplings seem to be subject to an additional conspiracy: when extrapolated to high energies, they give rise to a Higgs potential whose electroweak vacuum is metastable on cosmological time scales~\cite{Buttazzo:2013uya,Hiller:2024SMstability}. The coexistence of these 
two apparent fine-tunings motivates the question of whether they could have a common origin~\cite{Khoury:2021zao,Steingasser:2023ugv,Steingasser:2024hqi}.

A concrete realization of this idea is provided by the \textit{Higgs mass metastability bound}, which establishes a relation between the mass parameter of the Higgs potential and the scale at which its effective quartic coupling turns negative~\cite{Khoury:2021zao}. Under the assumption that the instability arises within the regime of validity of the Higgs effective field theory through the renormalization group (RG) evolution of the quartic coupling, the existence of a metastable electroweak minimum requires a sufficiently small Higgs mass.\footnote{While the original derivation of this bound relied on the assumption of Higgs-induced spontaneous symmetry breaking, it has since been shown that an analogous bound can be derived for the opposite sign of the Higgs mass term~\cite{Benevedes:2024tdq}.} Thus, any mechanism capable of explaining the metastability of the electroweak vacuum could simultaneously account for the smallness of the Higgs mass. While this observation does not in itself constitute a solution to the hierarchy problem, it reduces the problem of understanding two seemingly unrelated properties of the Higgs potential to that of understanding its metastability. For mechanisms capable of explaining the metastability see, e.g., Refs.~\cite{Khoury:2019yoo,Khoury2021Accessibility,KartvelishviliKhourySharma2021,Giudice:2021viw,Benevedes:2025qwt,Greljo:2026kho}.

An aspect of this approach that makes it particularly interesting from a phenomenological perspective is the sensitivity of the metastability bound to physics beyond the SM (BSM). In order for the bound to account for the observed value of the Higgs mass, the instability scale needs to be lowered by several orders of magnitude relative to its SM value. This can be achieved, for instance, through the introduction of additional fermions coupling to the Higgs with sufficiently large Yukawa couplings~\cite{Giudice:2021viw,Khoury:2021zao,Benevedes:2024tdq,Benevedes:2025qwt,Detering:2025lfn} or extended scalar sectors~\cite{DeteringYou2025,Galda:2025tqs}. However, the same interactions that lower the instability scale generically also shorten the lifetime of the electroweak vacuum, necessitating additional, stabilizing contributions to the 
Higgs potential. The simultaneous requirements of a sufficiently strong metastability bound and a vacuum lifetime compatible with the age of the Universe thus favor very 
specific classes of SM extensions and constrain their parameter spaces. Besides providing a guiding principle for model building, this observation renders this approach to the hierarchy problem experimentally falsifiable~\cite{Enguita:2025ybx,Detering:2025nmh}.

It is worth emphasizing that the metastability bound is rather conservative: it follows from the requirement that a metastable minimum exists, irrespective of its lifetime or the details of the mechanism responsible for its realization. While previous analyses have identified scenarios in which this bound lies remarkably close to the electroweak scale, further lowering it brings the field values relevant for its derivation increasingly close to the mass thresholds of the BSM particles. In this regime, the approximation underlying the conventional metastability bound, namely that the masses of these particles are dominated by their Higgs background-dependent contributions, is no longer necessarily justified.

The remainder of this article is structured as follows. In Sec.~\ref{sec:master_bound}, we formulate the metastability bound in terms of a general effective potential. In Sec.~\ref{sec:quadraticmasses}, we use this formulation to derive the refined metastability bound for particle spectra of the form $m_k^2=M_k^2+\gamma_k h^2$. In Sec.~\ref{sec:examples}, we first investigate the effect of a fermion mass threshold on the bound before considering the interplay of fermionic and bosonic thresholds. In particular, we identify regimes in which the upper bound on the Higgs mass lies below the mass of the fermion responsible for the instability. In the appendices, we establish the relation between the refined metastability bound and the beta function of the Higgs quartic coupling, discuss the range of validity of our one-loop analysis and provide the beta functions and matching conditions used in our numerical analysis.

\section{Refined metastability bound}
\label{sec:master_bound}
To understand how the presence of mass thresholds affects the metastability bound, it is useful to first formulate it independently of the precise form of the radiative corrections to the Higgs potential. The central observation is that the bound emerges from the requirement that the electroweak minimum exists. As the Higgs mass parameter increases, this minimum approaches and eventually merges with the adjacent maximum of the effective potential. This observation allows us to derive two general relations determining the critical field value and the corresponding upper bound on the Higgs mass. As a first application, we recover the conventional metastability bound in the limit in which the particle masses are dominated by their Higgs background-dependent contributions.

\subsection{General formulation}

We parametrize the effective Higgs potential as
\begin{align}
    V_{\rm eff}(\mu,h)  =V_{\rm eff}(\mu,0)-\frac{m_h^2(\mu)}{4}h^2 +\frac{\bar{\lambda}_{\rm eff}(\mu,h)}{4}h^4 ,
    \label{eq:Veffeff}
\end{align}
where $h$ denotes the neutral Higgs background field and $\mu$ the renormalization scale. The quantity we aim to constrain is the mass parameter $m_h^2(\mu)$, which we define to incorporate the complete quadratic contribution to the effective potential,
\begin{align}
    m_h^2(\mu)=-2\partial_h^2 V_{\rm eff}(\mu,h) \bigg|_{h=0} .
    \label{eq:master_mh2}
\end{align}
For a renormalizable tree-level Higgs potential, the parameter $m_h^2$ coincides with the physical Higgs mass squared in the symmetry-breaking vacuum. Beyond tree level, relating the two quantities requires taking into account the radiative corrections to the position of the electroweak minimum and the Higgs self-energy. From the perspective of the hierarchy problem, however, it is precisely the smallness of the quadratic contribution to the effective potential relative to the individual contributions of heavy particles that we seek to explain. In the following, we therefore refer to $m_h(\mu)$ as the Higgs mass, keeping in mind that the corresponding metastability bound constrains a renormalization-scale-dependent parameter.

Next, we absorb the remaining field dependence of the effective potential into the quantity $\bar{\lambda}_{\rm eff}$, defined through
\begin{align}
    \bar{\lambda}_{\rm eff}(\mu,h) \equiv \frac{4}{h^4}\left[ V_{\rm eff}(\mu,h)-V_{\rm eff}(\mu,0) +\frac{m_h^2(\mu)}{4}h^2 \right] .
    \label{eq:master_barlambda}
\end{align}
The quantity $\bar{\lambda}_{\rm eff}$ incorporates not only the effective quartic coupling, but also contributions to the potential that would conventionally be described in terms of higher-dimensional operators. This parametrization thus allows us to treat the effects of such contributions on the metastability bound without having to specify their precise field dependence.

To determine the bound, we first consider the stationary points of the potential in Eq.~\eqref{eq:Veffeff}. Disregarding the trivial solution at $h=0$, the condition $\partial_h V_{\rm eff}(\mu,h)=0$ can be expressed as
\begin{align}
    m_h^2(\mu) = h^2\left[ 2\bar{\lambda}_{\rm eff}(\mu,h) +\frac{h}{2}\partial_h\bar{\lambda}_{\rm eff}(\mu,h)    \right] \equiv F(h) .
    \label{eq:master_F}
\end{align}
Here and in the following, all field derivatives are evaluated at fixed renormalization scale. The metastability bound emerges if $F(h)$ exhibits a maximum in the range of field values relevant for the existence of the electroweak minimum. We denote the position of this maximum by $h_{\rm max}$ and its value by $F_{\rm max}\equiv F(h_{\rm max})$. If $\bar{\lambda}_{\rm eff}$ itself depends on $m_h^2$, the resulting condition on $m_h^2$ is implicit. Within the approximations employed in our numerical analysis, we can vary $m_h^2$ independently of $F(h)$. As $m_h^2$ approaches $F_{\rm max}$, the two solutions of Eq.~\eqref{eq:master_F} corresponding to the electroweak minimum and the adjacent maximum of the potential approach one another. For $m_h^2>F_{\rm max}$, both stationary points cease to exist. The existence of the electroweak minimum thus imposes the bound\footnote{For a visualization of this argument see, e.g., Ref.~\cite{Steingasser:2023ugv}.}
\begin{align}
    m_h^2(\mu)<F(h_{\rm max}) .
    \label{eq:existence_bound}
\end{align}
It remains to determine the position and the value of the maximum of $F(h)$. The condition $\partial_h F(h_{\rm max})=0$ yields
\begin{align}
    \bar{\lambda}_{\rm eff}(\mu,h_{\rm max})  =-&\frac{7h_{\rm max}}{8} \partial_h\bar{\lambda}_{\rm eff}(\mu,h_{\rm max}) -\frac{h_{\rm max}^2}{8}        \partial_h^2\bar{\lambda}_{\rm eff}(\mu,h_{\rm max}) .
    \label{eq:masterlambda}
\end{align}
Substituting this relation into Eq.~\eqref{eq:master_F}, we can express the upper bound on the Higgs mass entirely in terms of field derivatives of $\bar{\lambda}_{\rm eff}$ evaluated at $h_{\rm max}$,
\begin{align}
    m_h^2(\mu)<-\frac{h_{\rm max}^3}{4}\left[  5\partial_h\bar{\lambda}_{\rm eff}(\mu,h_{\rm max}) +h_{\rm max}\partial_h^2 \bar{\lambda}_{\rm eff}(\mu,h_{\rm max}) \right] .
    \label{eq:masterm}
\end{align}
Eqs.~\eqref{eq:masterlambda} and~\eqref{eq:masterm} constitute our general formulation of the Higgs mass metastability bound. Note that once $h_{\rm max}$ has been determined, the bound can be expressed solely in terms of the first and second field derivatives of $\bar{\lambda}_{\rm eff}$. 

\subsection{Recovery of the conventional metastability bound}
\label{sec:large_h}

We first consider the limit in which the masses of the particles contributing to the radiative corrections to the Higgs potential are dominated by their Higgs background-dependent contributions, $m_k^2(\mu,h)\simeq\gamma_k(\mu)h^2$. This encompasses the large-field limit of the SM and corresponds to the approximation underlying the conventional Higgs mass metastability bound~\cite{Buttazzo:2013uya,Khoury:2021zao}.

As we are interested in the vicinity of the instability scale, where the effective Higgs quartic coupling becomes small, the finite one-loop corrections to the quartic enter our analysis at leading order~\cite{Andreassen:2014gha,Khoury:2021zao}. We can determine these corrections using the Coleman--Weinberg formula~\cite{PhysRevD.7.1888,Martin:2001vx,Markkanen:2018bfx,Markkanen:2018cosmo,Mantziris:2022starobinsky},
\begin{align}
    \Delta V_{\rm eff}(\mu,h) =\frac{1}{4(4\pi)^2}\sum_k n_k m_k^4(\mu,h) \left[      \ln\left(\frac{m_k^2(\mu,h)}{\mu^2}\right)-d_k \right],
    \label{eq:Coleman_Weinberg}
\end{align}
where the sum runs over all particle species, $n_k$ denotes their number of degrees of freedom, with an additional minus sign for fermions, and $d_k$ is a species- and renormalization scheme-dependent constant. In the $\overline{\rm MS}$ scheme, $d_k=3/2$ for scalars and fermions and $d_k=5/6$ for massive gauge bosons.

For purely Higgs-dependent particle masses, the one-loop correction takes the particularly simple form
\begin{align}
    \Delta V_{\rm eff}(\mu,h) =\frac{h^4}{4(4\pi)^2}\sum_k n_k\gamma_k^2(\mu) \left[       \ln\left(\frac{\gamma_k(\mu)h^2}{\mu^2}\right)-d_k \right] .
    \label{eq:CWnoM}
\end{align}
In this approximation, the one-loop correction does not generate a quadratic contribution to the effective potential. We can thus identify the mass parameter $m_h^2$ defined in Eq.~\eqref{eq:master_mh2} with that appearing in the tree-level potential,
\begin{align}
    V_{\rm tree}(\mu,h) =V_{\rm tree}(\mu,0)-\frac{m_h^2(\mu)}{4}h^2 +\frac{\lambda(\mu)}{4}h^4 .
    \label{eq:PotSMTree}
\end{align}
The effect of the one-loop corrections can instead be absorbed entirely into the effective Higgs quartic coupling. Anticipating the field derivatives entering our master formulas, it is useful to distinguish the logarithmic field dependence of this correction from its explicitly field-independent part,
\begin{align}
    \Delta V_{\rm eff}(\mu,h) =\frac{h^4}{4}\left[        \Delta\lambda_\ell(\mu,h) +\Delta\lambda_{\rm n\ell}(\mu) \right] ,
\end{align}
where
\begin{align}
    \Delta\lambda_\ell(\mu,h) &\equiv\frac{2}{(4\pi)^2} \sum_k n_k\gamma_k^2(\mu) \ln\left(\frac{h}{\mu}\right),
    \label{eq:Delta_ell_large_h}\\
    \Delta\lambda_{\rm n\ell}(\mu) &\equiv\frac{1}{(4\pi)^2} \sum_k n_k\gamma_k^2(\mu) \left[\ln\left(\gamma_k(\mu)\right)-d_k\right] .
\end{align}
Combining the tree-level quartic with the explicitly field-independent part of the one-loop correction into the new parameter
\begin{align}
    \lambda_h(\mu)\equiv \lambda(\mu)+\Delta\lambda_{\rm n\ell}(\mu) ,
\end{align}
the effective potential takes the form
\begin{align}
    V_{\rm eff}(\mu,h) =V_{\rm eff}(\mu,0)-\frac{m_h^2(\mu)}{4}h^2 +\frac{1}{4}\left[\lambda_h(\mu)+\Delta\lambda_\ell(\mu,h) \right]h^4 .
    \label{eq:Veff_large_h}
\end{align}
Comparing this expression with our definition of $\bar{\lambda}_{\rm eff}$ in Eq.~\eqref{eq:master_barlambda}, we find
\begin{align}
    \bar{\lambda}_{\rm eff}(\mu,h) =\lambda_h(\mu)+\Delta\lambda_\ell(\mu,h) \equiv\lambda_{\rm eff}(\mu,h) .
\end{align}
Thus, in the limit considered here, $\bar{\lambda}_{\rm eff}$ coincides with the conventional effective Higgs quartic coupling.

Since the explicit field dependence of $\lambda_{\rm eff}$ is purely logarithmic, its first and second field derivatives satisfy
\begin{align}
    \partial_h\lambda_{\rm eff}(\mu,h)
    &=\frac{2}{(4\pi)^2h}\sum_k n_k\gamma_k^2(\mu),
    \label{eq:deriv_large_h}\\
    \partial_h^2\lambda_{\rm eff}(\mu,h)
    &=-\frac{1}{h}\partial_h\lambda_{\rm eff}(\mu,h) .
    \label{eq:derivs_large_h}
\end{align}
Our first master formula, Eq.~\eqref{eq:masterlambda}, thus reduces to
\begin{align}
    \lambda_{\rm eff}(\mu,h_{\rm max}) =-\frac{3}{4}h_{\rm max} \partial_h\lambda_{\rm eff}(\mu,h_{\rm max}) .
    \label{eq:crit_hmax_large_h}
\end{align}
To determine $h_{\rm max}$, it is convenient to evaluate this equation at the \textit{one-loop-improved instability scale} $\mu_I$, defined through
\begin{align}
    \lambda_h(\mu_I)=0 .
\end{align}
Equivalently, we define $\mu_I$ as the scale at which $\lambda_{\rm eff}(\mu_I,\mu_I)=0$, i.e., the effective quartic coupling vanishes when evaluated at $h=\mu=\mu_I$. With this choice, the condition determining $h_{\rm max}$ simplifies to
\begin{align}
    \Delta\lambda_\ell(\mu_I,h_{\rm max}) =-\frac{3}{4}h_{\rm max} \partial_h\Delta\lambda_\ell(\mu_I,h_{\rm max}) .
\end{align}
Substituting our explicit expressions for $\Delta\lambda_\ell$ and its derivative, we find that the dependence on the particle content and its couplings to the Higgs cancels, leaving
\begin{align}
    h_{\rm max}=e^{-3/4}\mu_I .
    \label{eq:h_max_mu_I_large_h}
\end{align}
While this relation between $h_{\rm max}$ and $\mu_I$ is independent of the model parameters, the same is not true for the metastability bound itself. Using Eqs.~\eqref{eq:derivs_large_h} and~\eqref{eq:h_max_mu_I_large_h}, our second master formula, Eq.~\eqref{eq:masterm}, becomes
\begin{align}
    m_h^2(\mu_I) &<-h_{\rm max}^3 \partial_h\lambda_{\rm eff}(\mu_I,h_{\rm max})\nonumber\\
    &=-e^{-9/4}\mu_I^3 \partial_h\lambda_{\rm eff}(\mu_I,h_{\rm max}) .
    \label{eq:metastability_large_h_0}
\end{align}
To understand the remaining dependence on the model parameters, recall that the Callan--Symanzik equation relates the coefficient of the logarithmic field dependence of the effective quartic to its beta function and the anomalous dimension of the Higgs field~\cite{WeinbergQFT2},
\begin{align}
    \frac{2}{(4\pi)^2}\sum_k n_k\gamma_k^2    =\beta_\lambda^{(1)}-4\gamma_H^{(1)}\lambda ,
\end{align}
where the superscript $(1)$ indicates a one-loop contribution. As discussed in the appendix, the contribution proportional to the anomalous dimension is suppressed by an additional loop factor in the vicinity of the instability scale, where $\lambda$ itself is effectively of one-loop order. Thus, near $\mu_I$, we have to leading order
\begin{align}
    \partial_h\lambda_{\rm eff}(\mu_I,h) \simeq \frac{\beta_\lambda(\mu_I)}{h} .
\end{align}
For $\beta_\lambda(\mu_I)<0$, as is necessary for the instability to develop towards larger field values, substituting this relation into Eq.~\eqref{eq:metastability_large_h_0} allows us to recover the conventional Higgs mass metastability bound~\cite{Buttazzo:2013uya,Khoury:2021zao,Steingasser:2023ugv},
\begin{align}
    m_h^2(\mu_I)<e^{-3/2} \left|\beta_\lambda(\mu_I)\right|\mu_I^2 .
    \label{eq:metastability_conventional}
\end{align}
The simplicity of this result can be traced back to the purely logarithmic field dependence of the effective Higgs quartic coupling. As we will see in the following, this property is lost once field-independent contributions to the particle masses become relevant.

\section{Metastability bound near mass thresholds}\label{sec:quadraticmasses}
The derivation of the conventional metastability bound relies on the assumption that, for field values in the vicinity of $h_{\rm max}$, the particle masses are dominated by their Higgs background-dependent contributions. This assumption becomes increasingly difficult to justify precisely in the regimes of interest for the hierarchy problem, where the instability scale lies close to the mass thresholds of the BSM particles responsible for lowering it. To understand how the presence of such thresholds affects the metastability bound, we consider models in which the particle masses are of the form $m_k^2(\mu,h)=M_k^2+\gamma_k(\mu)h^2$ and the tree-level Higgs potential remains unmodified.

\subsection{Analytical derivation}
\label{sec:threshold_bound}

In the following, we distinguish between SM particles, labelled by the indices $\{i,j\}$, and BSM particles, labelled by $\{a,b\}$, while $\{k,n\}$ run over all particle species. We can write the one-loop effective potential as
\begin{align}
    V_{\rm eff}(\mu,h) =&\,V_{\rm tree}(\mu,0) -\frac{m^2(\mu)}{4}h^2 +\frac{\lambda(\mu)}{4}h^4 \nonumber\\
    &+\frac{1}{4(4\pi)^2}\sum_k n_k (M_k^2+\gamma_k h^2)^2 \left[ \ln\left(\frac{M_k^2+\gamma_k h^2}{\mu^2}\right) -d_k \right],
    \label{eq:Veff_threshold}
\end{align}
where $M_i\equiv 0$ for the SM particles, and we suppress the scale dependence of the parameters entering the one-loop correction. Unlike in the previous section, the one-loop corrections now also contribute to the quadratic term of the effective potential. We therefore distinguish between the tree-level mass parameter $m^2$ and the parameter $m_h^2$ defined in Eq.~\eqref{eq:master_mh2}, on which we 
aim to establish a bound.

As in the previous section, the SM particles do not contribute to the quadratic term of the effective potential. Evaluating Eq.~\eqref{eq:master_mh2}, we thus obtain
\begin{align}
    m_h^2(\mu) =m^2(\mu) -\frac{2}{(4\pi)^2}\sum_a n_a M_a^2\gamma_a \left[ \ln\left(\frac{M_a^2}{\mu^2}\right) -d_a+\frac{1}{2} \right].
    \label{eq:mh2_threshold}
\end{align}
Having determined the quadratic contribution to the effective potential, we can now calculate $\bar{\lambda}_{\rm eff}$ using Eq.~\eqref{eq:master_barlambda}. Distinguishing between the SM and BSM contributions to the one-loop correction, we find
\begin{align}
    \frac{h^4}{4}\bar{\lambda}_{\rm eff}(\mu,h)  =&\,\frac{m_h^2-m^2}{4}h^2 +\frac{\lambda(\mu)}{4}h^4 +\Delta V_{\rm SM}(\mu,h) +\Delta V_{\rm BSM}(\mu,h) -\Delta V_{\rm BSM}(\mu,0).
\end{align}
As in the previous section, it is useful to isolate the explicitly field-dependent contributions to 
$\bar{\lambda}_{\rm eff}$. To this end, we decompose the logarithms entering the BSM contribution according to
\begin{align}
    \ln\left(\frac{M_a^2+\gamma_a h^2}{\mu^2}\right) =\ln\left(\frac{M_a^2}{\mu^2}\right)  +\ln\left(1+\frac{\gamma_a h^2}{M_a^2}\right).
\end{align}
Using this decomposition together with Eq.~\eqref{eq:mh2_threshold}, we can collect the terms without explicit field dependence in the quantity
\begin{align}
    \lambda_0(\mu)\equiv &\,\lambda(\mu) +\frac{1}{(4\pi)^2}\sum_i n_i\gamma_i^2    \left[\ln(\gamma_i)-d_i\right] +\frac{1}{(4\pi)^2}\sum_a n_a\gamma_a^2 \left[  \ln\left(\frac{M_a^2}{\mu^2}\right)-d_a \right].
    \label{eq:lambda0_threshold}
\end{align}
We can then express $\bar{\lambda}_{\rm eff}$ as
\begin{align}
    \bar{\lambda}_{\rm eff}(\mu,h) =\,\lambda_0(\mu) +\frac{1}{(4\pi)^2}\Bigg[& 2\sum_i n_i\gamma_i^2 \ln\left(\frac{h}{\mu}\right) -\sum_a n_a\frac{M_a^2\gamma_a}{h^2} \nonumber\\
    &+\sum_a n_a \frac{(M_a^2+\gamma_a h^2)^2}{h^4} \ln\left(1+\frac{\gamma_a h^2}{M_a^2}\right) \Bigg].
    \label{eq:barlambdasq}
\end{align}
While the SM contribution reproduces the familiar logarithmic field dependence of the effective quartic, the presence of field-independent BSM masses gives rise to a qualitatively different field dependence. Note, however, that although the last two terms in Eq.~\eqref{eq:barlambdasq} are individually singular in the limit $h\to 0$, their sum remains finite.

We can now apply our master formulas, Eqs.~\eqref{eq:masterlambda} and~\eqref{eq:masterm}, to determine the metastability bound. Calculating the first field derivative of $\bar{\lambda}_{\rm eff}$ and combining the SM and BSM contributions where possible, we obtain
\begin{align}
    \partial_h\bar{\lambda}_{\rm eff}(\mu,h) =&\,\frac{2}{(4\pi)^2h}    \sum_k n_k\gamma_k^2
    \nonumber\\
    &+\frac{4}{(4\pi)^2h^5}\sum_a n_a M_a^2 \left[ \gamma_a h^2 -(M_a^2+\gamma_a h^2) \ln\left(1+\frac{\gamma_a h^2}{M_a^2}\right) \right].
    \label{eq:dbarlambdasq}
\end{align}
The first term coincides with the result obtained in Sec.~\ref{sec:large_h}, while the second term arises due to the field-independent BSM masses. To calculate the metastability bound, we require the combination $5\partial_h\bar{\lambda}_{\rm eff} +h\partial_h^2\bar{\lambda}_{\rm eff}$ entering Eq.~\eqref{eq:masterm}. Anticipating this combination, it is useful to express the second derivative as
\begin{align}
    \partial_h^2\bar{\lambda}_{\rm eff}(\mu,h) =&-\frac{5}{h}\partial_h\bar{\lambda}_{\rm eff}(\mu,h) +\frac{8}{(4\pi)^2h^2}\sum_k n_k\gamma_k^2 \nonumber\\
    &-\frac{8}{(4\pi)^2h^4}\sum_a n_a M_a^2\gamma_a \ln\left(1+\frac{\gamma_a h^2}{M_a^2}\right).
    \label{eq:ddbarlambdasq}
\end{align}
Substituting this expression into Eq.~\eqref{eq:masterm}, the terms proportional to $\partial_h\bar{\lambda}_{\rm eff}$ cancel, leaving the relatively simple expression
\begin{align}
    m_h^2(\mu)<F_{\rm max} =&-\frac{2h_{\rm max}^2}{(4\pi)^2} \sum_k n_k\gamma_k^2 +\frac{2}{(4\pi)^2}\sum_a n_a M_a^2\gamma_a \ln\left(1+\frac{\gamma_a h_{\rm max}^2}{M_a^2}\right).
    \label{eq:mh2bound_threshold}
\end{align}
In the limit $M_a\to 0$, the second term vanishes, and we recover the expression for $F_{\rm max}$ obtained in the previous section. 

Note that the apparent quadratic dependence of the second term in Eq.~\eqref{eq:mh2bound_threshold} on the field-independent particle masses does not imply that arbitrarily heavy particles can give rise to arbitrarily large threshold corrections. Indeed, for $M_a^2\gg\gamma_a h_{\rm max}^2$, expanding the logarithm to leading order in $\gamma_a h_{\rm max}^2/M_a^2$ yields a contribution that precisely cancels that of the same particle to the first term. Note, however, that although Eq.~\eqref{eq:mh2bound_threshold} exhibits no explicit dependence on the renormalization scale, the same is in general not true for higher-order corrections. As discussed in Appendix~\ref{sec:two-loop}, a sufficiently large hierarchy between the particle masses and $h_{\rm max}$ can thus give rise to large logarithms, compromising the convergence of the perturbative expansion. In this regime, the heavy particles should instead be integrated out.

It remains to determine how the presence of field-independent particle masses affects the value of $h_{\rm max}$. Substituting Eqs.~\eqref{eq:dbarlambdasq} and~\eqref{eq:ddbarlambdasq} into our first master formula, Eq.~\eqref{eq:masterlambda}, we obtain
\begin{align}
    \bar{\lambda}_{\rm eff}(\mu,h_{\rm max})  =&-\frac{3}{2(4\pi)^2}\sum_k n_k\gamma_k^2 -\frac{1}{(4\pi)^2h_{\rm max}^2} \sum_a n_a M_a^2\gamma_a \nonumber\\
    &+\frac{1}{(4\pi)^2}\sum_a n_a \frac{M_a^2(M_a^2+2\gamma_a h_{\rm max}^2)}         {h_{\rm max}^4} \ln\left(1+\frac{\gamma_a h_{\rm max}^2}{M_a^2}\right).
\end{align}
Comparing this expression with our result for $\bar{\lambda}_{\rm eff}$ in Eq.~\eqref{eq:barlambdasq}, we find that the terms proportional to $M_a^2/h_{\rm max}^2$ cancel, while the coefficients of the remaining BSM logarithms simplify to $\gamma_a^2$. Restoring the definition of $\lambda_0(\mu)$ in Eq.~\eqref{eq:lambda0_threshold}, we can furthermore combine the field-dependent and field-independent logarithms. We thus arrive at
\begin{align}
    0=(4\pi)^2\lambda(\mu) +\sum_k n_k\gamma_k^2 \left[ \ln\left(\frac{M_k^2+\gamma_k h_{\rm max}^2}{\mu^2}\right) -d_k+\frac{3}{2}\right].
    \label{eq:hmaxbeautiful}
\end{align}
Together, Eqs.~\eqref{eq:mh2bound_threshold} and~\eqref{eq:hmaxbeautiful} give the refined metastability bound to particle spectra containing field-independent mass contributions of the form discussed in this section.

From these two equations, we can identify two ways in which the presence of field-independent particle masses affects the metastability bound. Besides modifying the value of $h_{\rm max}$ through Eq.~\eqref{eq:hmaxbeautiful}, they also contribute explicitly to the bound through the second term of Eq.~\eqref{eq:mh2bound_threshold}. While the latter contribution is negative for fermions and positive for bosons, understanding the combined effect of both corrections requires a more detailed understanding of the dependence of $h_{\rm max}$ on the particle masses. To this end, it is useful to first revisit the definition of the instability scale introduced in the previous section.

\subsection{Refined instability scale}
\label{sec:refined_instability}

In the derivation of the conventional metastability bound, the one-loop-improved instability scale $\mu_I$ provided a natural choice for the renormalization scale. In the presence of relevant mass thresholds, however, this choice becomes more subtle. If the instability develops below one of these thresholds, the running quartic coupling at $\mu_I$ may belong to a different effective field theory than the one in which we calculate the Coleman--Weinberg potential. On the other hand, choosing the renormalization scale to coincide with a particle mass would not recover our previous scale choice in the limit of vanishing field-independent masses.

To accommodate both regimes, it is useful to distinguish between the renormalization scale and the Higgs field value at which the effective quartic coupling vanishes. Recall that our definition of the instability scale in Sec.~\ref{sec:large_h} can equivalently be expressed as $\lambda_{\rm eff}(\mu_I,\mu_I)=0$. We therefore introduce a \textit{reference instability field} $h_I(\mu)$, defined through
\begin{align}
    0=(4\pi)^2\lambda(\mu) +\sum_k n_k\gamma_k^2(\mu) \left[ \ln\left( \frac{\gamma_k(\mu)h_I^2(\mu)}{\mu^2} \right)-d_k \right].
    \label{eq:reference_instability}
\end{align}
For a given set of couplings evaluated at the scale $\mu$, $h_I(\mu)$ thus corresponds to the field value at which the effective quartic would vanish if we were to neglect the field-independent contributions to the particle masses entering the Coleman--Weinberg potential. In defining $h_I(\mu)$, we assume that $\gamma_k>0$ for all species contributing to Eq.~\eqref{eq:reference_instability} and that $\sum_k n_k\gamma_k^2\neq 0$. Species with $\gamma_k=0$ do not contribute to the field dependence of the potential and are omitted from this sum.

The usefulness of this definition becomes apparent when combining Eqs.~\eqref{eq:hmaxbeautiful} and~\eqref{eq:reference_instability}. Doing so allows us to eliminate both the running quartic coupling and the constants $d_k$ from the equation determining $h_{\rm max}$,
\begin{align}
    0=\sum_k n_k\gamma_k^2(\mu) \left[ \ln\left(  \frac{M_k^2+\gamma_k(\mu)h_{\rm max}^2}{\gamma_k(\mu)h_I^2(\mu)} \right)+\frac{3}{2} \right],
    \label{eq:hmax_refined_instability}
\end{align}
where $M_i=0$ for the SM particles. In the limit $M_k\to 0$, the expression in square brackets becomes independent of the particle species, allowing us to recover
\begin{align}
    h_{\rm max}=e^{-3/4}h_I(\mu).
\end{align}
With the choice $\mu=\mu_I$, for which $h_I(\mu_I)=\mu_I$, this coincides with our previous result, Eq.~\eqref{eq:h_max_mu_I_large_h}.

To recover this choice of renormalization scale whenever possible, while ensuring that the running parameters are evaluated above all relevant mass thresholds or at the largest of them, we adopt the prescription
\begin{align}
    \mu_*=\max\left[h_I(\mu_*),M_1,M_2,\ldots\right],
    \label{eq:refined_RG_scale}
\end{align}
where the maximum is taken only over the masses of those particles whose contributions are retained explicitly in the effective potential, while heavier particles are to be integrated out.

If the solution of $h_I(\mu)=\mu$ lies above all relevant mass thresholds, this prescription reproduces our previous choice, $\mu_*=\mu_I$. Conversely, if the reference instability field evaluated at the largest of the relevant particle masses lies below this mass, the latter determines the renormalization scale. In the following, we will consistently evaluate Eqs.~\eqref{eq:mh2bound_threshold} and~\eqref{eq:hmax_refined_instability} at $\mu=\mu_*$.

\subsection{Analytical limits and physical interpretation}
\label{sec:analytical_limits}

To gain analytical understanding of how $h_{\rm max}$ depends on the field-independent particle masses, we consider the SM extended by a single BSM particle species with squared mass $m_*^2(\mu_*,h)=M_*^2+\gamma_*(\mu_*)h^2$. For this example, the equation determining $h_{\rm max}$, Eq.~\eqref{eq:hmax_refined_instability}, can be rewritten as
\begin{align}
    0=&\left(\sum_k n_k\gamma_k^2\right) \left[ \ln\left(\frac{h_{\rm max}^2}{h_I^2(\mu_*)}\right) +\frac{3}{2} \right]  +n_*\gamma_*^2 \ln\left(1+\frac{M_*^2}{\gamma_*h_{\rm max}^2}\right).
\end{align}
Introducing the parameter
\begin{align}
    C\equiv\frac{n_*\gamma_*^2}{\sum_k n_k\gamma_k^2},  \label{eq:C_single_BSM}
\end{align}
which quantifies the relative importance of the BSM contribution to the effective quartic in the large-field limit\footnote{In the regime in which the contribution proportional to the Higgs anomalous dimension can be neglected, as discussed in 
Sec.~\ref{sec:large_h} and in the appendix, we can interpret $C\simeq\beta_\lambda^{\rm BSM}/\beta_\lambda$.}, we obtain
\begin{align}
    h_{\rm max}^2 =e^{-3/2}h_I^2(\mu_*) \left(1+\frac{M_*^2}{\gamma_*h_{\rm max}^2}\right)^{-C}.\label{eq:hmax_single_BSM}
\end{align}
For given values of $h_I(\mu_*)$ and the running couplings, the importance of the mass threshold thus depends both on the relative contribution of the BSM particle to the logarithmic field dependence of the effective quartic in the large-field limit and on the fraction of its mass arising from the Higgs background at $h=h_{\rm max}$. In particular, we recover $h_{\rm max}\simeq e^{-3/4}h_I(\mu_*)$ provided that
\begin{align}
    \left|C\ln\left(1+\frac{M_*^2}{\gamma_*h_{\rm max}^2}\right)\right|\ll 1 .
    \nonumber
\end{align}
For $|C|$ of order unity, this requires that the Higgs-induced contribution to the squared mass dominate over its field-independent contribution.

Of particular interest in the context of the metastability bound is the limit in which the BSM particle couples sufficiently strongly to the Higgs for its contribution to dominate over those of the SM particles. In this 
limit we have
\begin{align}
    C=\frac{n_*\gamma_*^2}
    {n_*\gamma_*^2+\sum_i n_i\gamma_i^2}
    \simeq 1,
\end{align}
such that Eq.~\eqref{eq:hmax_single_BSM} can be solved analytically,
\begin{align}
    h_{\rm max}^2 \simeq e^{-3/2}h_I^2(\mu_*)-\frac{M_*^2}{\gamma_*(\mu_*)} .
    \label{eq:hmax_BSM_dominated}
\end{align}
Substituting Eq.~\eqref{eq:hmax_BSM_dominated} into Eq.~\eqref{eq:mh2bound_threshold} and neglecting the SM contributions, we find
\begin{align}
    F_{\rm max}\simeq -\frac{2n_*\gamma_*^2}{(4\pi)^2} \Bigg\{& e^{-3/2}h_I^2(\mu_*) -\frac{M_*^2}{\gamma_*} \left[ \ln\left(\frac{\gamma_*h_I^2(\mu_*)}{M_*^2}\right)  -\frac{1}{2} \right] \Bigg\}.
    \label{eq:Fmax_BSM_dominated}
\end{align}
Near the instability scale, the prefactor corresponds to $-\beta_\lambda^{\rm BSM}\simeq-\beta_\lambda$, which is positive for a fermion. To determine the sign of the second term in curly brackets, recall from Eq.~\eqref{eq:hmax_BSM_dominated} that a nonvanishing critical field value requires $M_*^2<e^{-3/2}\gamma_*h_I^2(\mu_*)$. The logarithm in Eq.~\eqref{eq:Fmax_BSM_dominated} is thus larger than $3/2$, such that the term proportional to $M_*^2$ is necessarily negative. For given values of $h_I(\mu_*)$ and $\gamma_*(\mu_*)$, the presence of a field-independent fermion mass therefore lowers the metastability bound. Indeed, both effects identified in Sec.~\ref{sec:threshold_bound} act in the same direction: besides lowering the critical field value, the field-independent fermion mass gives rise to a negative explicit threshold correction in Eq.~\eqref{eq:mh2bound_threshold}.

Note, however, that the analytical solution in Eq.~\eqref{eq:hmax_BSM_dominated} only gives rise to a nontrivial critical field value for $M_*^2<e^{-3/2}\gamma_*h_I^2(\mu_*)$. Close to the saturation of this inequality, the previously neglected SM contributions can become relevant, in which case we need to resort to the full Eq.~\eqref{eq:hmax_single_BSM}.

\section{Fermionic and scalar threshold effects}
\label{sec:examples}
Lowering the instability scale through the introduction of additional fermions generically also shortens the lifetime of the electroweak vacuum, motivating the introduction of additional, stabilizing bosonic degrees of freedom. It is thus particularly interesting to investigate how the interplay of these two contributions to the RG evolution of the Higgs quartic coupling is reflected in their respective threshold corrections to the metastability bound. We first consider the SM extended by a heavy neutral lepton before supplementing it with an additional scalar singlet.

\subsection{Fermion thresholds}
\label{sec:Fermion_Example}

As a first application of our results, we consider the SM extended by a Dirac fermion $\Psi$, which we assume to transform as a singlet under the SM gauge group and carry a lepton number of one. Assuming lepton number conservation, the Lagrangian of this model is given by
\begin{align}
    \mathcal L =&\,\mathcal L_{\rm SM} +\overline{\Psi}(i\gamma^\mu\partial_\mu-M_\Psi)\Psi -\left[ \sum_{\alpha=e,\mu,\tau}Y_\Psi^\alpha \overline{L_\alpha}\widetilde H\Psi_R +\mathrm{h.c.} \right],
\end{align}
where $L_\alpha$ denote the SM lepton doublets and $\widetilde H=i\sigma_2 H^*$. In a neutral Higgs background $H=(0,h/\sqrt{2})^T$, the squared mass of the new fermion is given by~\cite{Batell:2017cmf}
\begin{align}
    m_\Psi^2(\mu,h) =M_\Psi^2+\frac{y_\Psi^2(\mu)}{2}h^2, \qquad y_\Psi^2\equiv\sum_\alpha |Y_\Psi^\alpha|^2 .
\end{align}
Thus, the contribution of the new fermion to the effective Higgs potential depends only on the norm of the Yukawa vector $Y_\Psi$. The same is true for the RG evolution of the relevant parameters provided we neglect the charged-lepton Yukawa couplings, whose contributions to the beta functions are suppressed relative to those of the top quark by factors of $\mathcal{O}(y_\tau^2/y_t^2)\sim 10^{-4}$ or smaller. In this approximation, we can parametrize the metastability bound in terms of only two BSM parameters, $M_\Psi$ and $y_\Psi(M_\Psi)$.

The contribution of $\Psi$ to the Coleman--Weinberg potential is characterized by the parameters
\begin{align}
    n_\Psi=-4,\qquad \gamma_\Psi=\frac{y_\Psi^2}{2},\qquad d_\Psi=\frac{3}{2},
\end{align}
such that
\begin{align}
    \Delta V_\Psi(\mu,h) =-\frac{1}{(4\pi)^2} \left(M_\Psi^2+\frac{y_\Psi^2}{2}h^2\right)^2 \left[ \ln\left( \frac{M_\Psi^2+y_\Psi^2h^2/2}{\mu^2} \right)-\frac{3}{2} \right].
\end{align}
Above the mass threshold $M_\Psi$, the new Yukawa interaction furthermore contributes to the one-loop beta function of the Higgs quartic coupling according to
\begin{align}
    \Delta\beta_\lambda =\frac{1}{(4\pi)^2}\left(4\lambda y_\Psi^2-2y_\Psi^4 \right).
\end{align}
For sufficiently large values of $y_\Psi$, the negative contribution proportional to $y_\Psi^4$ dominates, allowing for a significant lowering of the instability scale relative to its SM value.

For the model considered here, the condition determining $h_{\rm max}$ in Eq.~\eqref{eq:hmax_single_BSM} takes the form
\begin{align}
    h_{\rm max}^2  =e^{-3/2}h_I^2(\mu_*) \left( 1+\frac{2M_\Psi^2}{y_\Psi^2h_{\rm max}^2} \right)^{-C_\Psi}, \qquad {\rm where} \qquad  C_\Psi =\frac{-y_\Psi^4}{\displaystyle\sum_k n_k\gamma_k^2}.
    \label{eq:hmax_fermion}
\end{align}
Here, all running couplings are evaluated at the renormalization scale $\mu_*$, which is in this case determined through
\begin{align}
    \mu_*=\max\left[h_I(\mu_*),M_\Psi\right].
\end{align}
Since for a fermion the explicit threshold contribution to Eq.~\eqref{eq:mh2bound_threshold} is negative, a positive metastability bound requires $\sum_k n_k\gamma_k^2<0$, and thus $C_\Psi>0$. For given values of $h_I(\mu_*)$ and the running couplings, the presence of a field-independent fermion mass consequently lowers the critical field value.

This effect is particularly transparent in the BSM-dominated limit discussed in Sec.~\ref{sec:analytical_limits}. For $C_\Psi\simeq 1$, Eq.~\eqref{eq:hmax_BSM_dominated} reduces to
\begin{align}
    h_{\rm max}^2 \simeq e^{-3/2}h_I^2(\mu_*) -\frac{2M_\Psi^2}{y_\Psi^2}.
    \label{eq:hmax_fermion_dominated}
\end{align}
In addition to lowering $h_{\rm max}$, the field-independent fermion mass gives rise to a negative contribution to the metastability bound itself. Specializing Eq.~\eqref{eq:mh2bound_threshold} to the present model, we obtain
\begin{align}
    m_h^2(\mu_*)<F_{\rm max} =&-\frac{2h_{\rm max}^2}{(4\pi)^2} \sum_k n_k\gamma_k^2 -\frac{4M_\Psi^2y_\Psi^2}{(4\pi)^2} \ln\left( 1+\frac{y_\Psi^2h_{\rm max}^2}{2M_\Psi^2} \right).
    \label{eq:mh2bound_fermion}
\end{align}
Both effects thus strengthen the metastability bound, and can become significant once the field-independent and Higgs-induced contributions to the fermion mass are of comparable magnitude.

To assess the importance of these corrections, we calculate the metastability bound throughout the $(M_\Psi,y_\Psi(M_\Psi))$ parameter space using both the conventional and the refined expressions. For each point, we determine the RG evolution of the couplings, taking into account the contributions of $\Psi$ above its mass threshold $M_\Psi$. The coefficients entering the SM contribution to the Coleman--Weinberg potential are summarized in Table~\ref{tab:SM_CW_coefficients}. In our numerical analysis, we neglect the contributions of the Higgs and Goldstone bosons to the Coleman--Weinberg potential, since their proportionality to $\lambda^2$ renders them subleading in the vicinity of the instability scale according to the power counting of Appendix~\ref{sec:power_counting}.

\begin{table}[htbp]
    \centering
    \renewcommand{\arraystretch}{1.4}
    \begin{tabular}{lccc}
        \toprule
        Particle species $i$ & $n_i$ & $\gamma_i$ & $d_i$ \\
        \midrule
        $W^\pm$
            & $6$ & $\frac{g_2^2}{4}$ & $\frac{5}{6}$ \\
        $Z$
            & $3$ & $\frac{g_1^2+g_2^2}{4}$ & $\frac{5}{6}$ \\
        Quarks $(q=u,d,c,s,t,b)$
            & $-12$ & $\frac{y_q^2}{2}$ & $\frac{3}{2}$ \\
        Charged leptons $(\ell=e,\mu,\tau)$
            & $-4$ & $\frac{y_\ell^2}{2}$ & $\frac{3}{2}$ \\
        Higgs
            & $1$ & $3\lambda$ & $\frac{3}{2}$ \\
        Charged Goldstone bosons
            & $2$ & $\lambda$ & $\frac{3}{2}$ \\
        Neutral Goldstone boson
            & $1$ & $\lambda$ & $\frac{3}{2}$ \\
        \midrule
        Photon
            & $2$ & $0$ & -- \\
        Gluons
            & $16$ & $0$ & -- \\
        Neutrinos $(\nu_e,\nu_\mu,\nu_\tau)$
            & $-2$ & $0$ & $\frac{3}{2}$ \\
        \bottomrule
    \end{tabular}
    \caption{Standard Model coefficients entering the one-loop Coleman--Weinberg potential in Landau gauge and in the large-field limit, $m_i^2(h)\simeq\gamma_i h^2$. Fermionic multiplicities are given per flavor. Field-independent contributions and ghost contributions are omitted from the effective Higgs potential.}
    \label{tab:SM_CW_coefficients}
\end{table}

Using the running couplings at each parameter point, we determine the reference instability field and the renormalization scale $\mu_*$ from Eqs.~\eqref{eq:reference_instability} and~\eqref{eq:refined_RG_scale}. Having obtained $h_{\rm max}$ by solving Eq.~\eqref{eq:hmax_fermion}, we can then calculate the refined metastability bound using Eq.~\eqref{eq:mh2bound_fermion}. In the following, we denote the corresponding upper limit on the Higgs mass by $m_{h,\rm crit}\equiv\sqrt{F_{\rm max}}$.

For the conventional metastability bound, we evaluate Eq.~\eqref{eq:metastability_conventional} using the leading-order relation $\beta_\lambda(\mu_I)\simeq 2\sum_k n_k\gamma_k^2(\mu_I)/(4\pi)^2$ derived in Appendix~\ref{sec:power_counting}. Thus, while we evolve the couplings at two-loop order, we evaluate both the conventional and the refined metastability bounds using the one-loop effective potential.

\begin{figure}[t]
    \centering
    \includegraphics[width=0.9\linewidth]
        {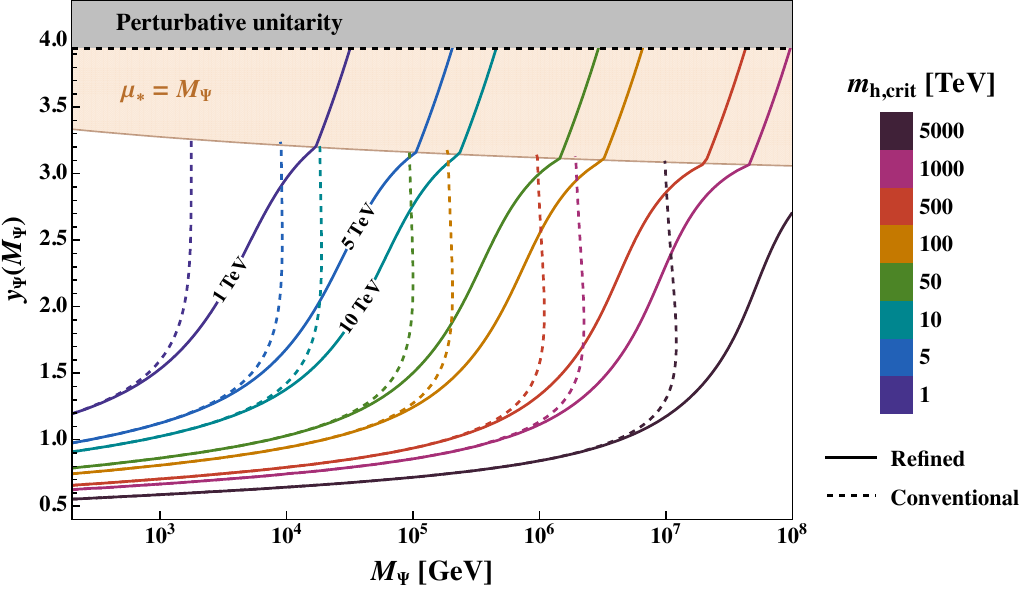}
    \caption{Contours of the critical Higgs mass $m_{h,\rm crit}$ in the $(M_\Psi,y_\Psi(M_\Psi))$ plane. Solid and dashed curves denote the refined and conventional metastability bounds, respectively, obtained using identical input parameters and RG evolution. Curves of the same color correspond to the same value of $m_{h,\rm crit}$, indicated in TeV by the colorbar. The orange region corresponds to $h_I(M_\Psi)\leq M_\Psi$, such that $\mu_*=M_\Psi$. Below this region, both bounds are evaluated at $\mu_*=\mu_I$. The grey region lies beyond the tree-level perturbative unitarity bound $y_\Psi^2(M_\Psi)\leq 4\pi(\sqrt{5}-1)$
    ~\cite{UrquiaCalderon:2024unitarity}.}
    \label{fig:fermion_metastability}
\end{figure}

In Fig.~\ref{fig:fermion_metastability}, we compare our refined metastability bound with the conventional result given in Eq.~\eqref{eq:metastability_conventional}. As expected, both expressions agree for sufficiently small values of the Yukawa coupling, for which the instability scale lies well above the fermion mass threshold. For larger values of $y_\Psi$, however, the two sets of contours behave qualitatively differently. While the contours obtained using the conventional bound become almost vertical, those of our refined bound extend to significantly larger values of $M_\Psi$.

Conversely, for given values of the fermion mass and Yukawa coupling, taking into account the threshold effects can give rise to considerably stronger metastability bounds than previously anticipated. For instance, for $M_\Psi\simeq 9.2\,{\rm TeV}$ and $y_\Psi(M_\Psi)\simeq 2.9$, including the field-independent fermion mass lowers the critical Higgs mass from $5\,{\rm TeV}$ to $1\,{\rm TeV}$. 

\begin{figure}[ht]
    \centering
    \includegraphics[width=0.9\linewidth]
        {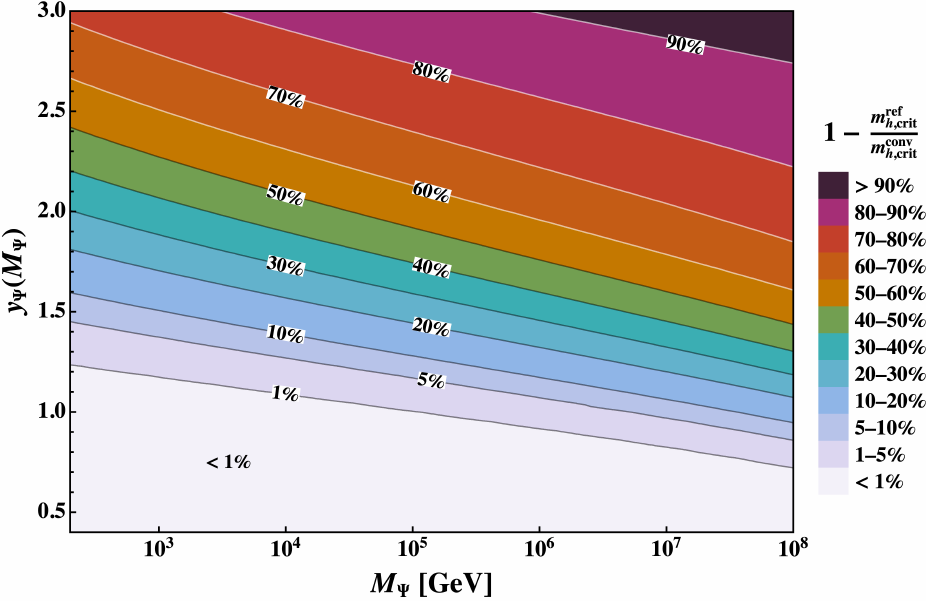}
    \caption{Relative reduction in the critical Higgs mass due to fermion threshold effects. The contours correspond to fixed values of $1-m_{h,\rm crit}^{\rm ref}/m_{h,\rm crit}^{\rm conv}$, expressed as percentages. Throughout the parameter space shown, both prescriptions employ the same renormalization scale $\mu_*=\mu_I$, such that their difference arises entirely from retaining the field-independent fermion mass in the Coleman--Weinberg potential.}
    \label{fig:fermion_metastability_reduction}
\end{figure}

To quantify the importance of the threshold corrections throughout the parameter space, we show in Fig.~\ref{fig:fermion_metastability_reduction} the relative reduction in $m_{h,\rm crit}$ obtained using our refined bound. For a fermion mass of $M_\Psi=1\,{\rm TeV}$, the reduction amounts to roughly $10\%$ ($60\%$) for $y_\Psi(M_\Psi)=1.5$ ($2.5$), while for larger fermion masses and Yukawa couplings it can exceed $90\%$.

It is particularly interesting to observe that all points shown in Fig.~\ref{fig:fermion_metastability_reduction} lie in the regime $\mu_I>M_\Psi$, in which both the conventional and refined bounds are evaluated at the same renormalization scale. Thus, the instability scale lying above the fermion mass threshold is not in itself sufficient to justify the conventional metastability bound. The relevant condition is instead that the Higgs-induced contribution to the fermion mass at the critical field value dominate over its field-independent contribution, $M_\Psi^2\ll y_\Psi^2(\mu_I)h_{\rm max}^2/2$.

Note, however, that the cancellation between the two terms in Eq.~\eqref{eq:mh2bound_fermion} responsible for the strongest reductions in Fig.~\ref{fig:fermion_metastability_reduction} can also enhance the relative importance of higher-order corrections. We discuss the implications of this observation for the perturbative reliability of our results in Appendix~\ref{sec:fermion_perturbativity}.

\subsection{Interplay of fermion and scalar thresholds}
\label{sec:Fermion_Scalar_Example}

To investigate the interplay of fermionic and bosonic threshold effects, we extend this model by a real SM singlet scalar $S$ with Lagrangian
\begin{align}
    \Delta\mathcal L_S  =\frac{1}{2}\partial_\mu S\partial^\mu S  -\frac{1}{2}M_S^2S^2  -\frac{\kappa}{2}H^\dagger H S^2  -\frac{\lambda_S}{4}S^4 .
\end{align}
For $M_S^2>0$, $\kappa>0$ and $\lambda_S>0$, the tree-level potential is minimized in the singlet direction at $S=0$ for arbitrary values of the Higgs background field. The tree-level Higgs potential thus remains unchanged when integrating out $S$, allowing us to isolate the radiative effects of the additional scalar on the metastability bound.

Along this trajectory, the squared masses of the two BSM particles are given by
\begin{align}
    m_\Psi^2(\mu,h)=M_\Psi^2+\frac{y_\Psi^2(\mu)}{2}h^2 ,   \qquad   m_S^2(\mu,h)=M_S^2+\frac{\kappa(\mu)}{2}h^2 .
    \label{eq:fermion_scalar_masses}
\end{align}
While $\lambda_S$ does not enter the one-loop effective Higgs potential explicitly, it affects the metastability bound through the RG evolution of the portal coupling. Neglecting the charged-lepton Yukawa couplings as in the previous subsection, the metastability bound can thus be parametrized in terms of five independent BSM parameters,
\begin{align}
    M_\Psi,\qquad y_\Psi(M_\Psi),\qquad M_S,\qquad \kappa(M_S),\qquad \lambda_S(M_S) .
\end{align}
At the order considered here, $\lambda_S$ enters neither the beta function of the Higgs quartic coupling nor its matching conditions explicitly. Its effect on the bound thus arises indirectly through the running of $\kappa$.

The contribution of $\Psi$ to the Coleman--Weinberg potential is unchanged from the previous subsection, while that of the additional scalar is characterized by
\begin{align}
    n_S=1,\qquad \gamma_S=\frac{\kappa}{2},\qquad d_S=\frac{3}{2}.
\end{align}
Above both mass thresholds, the combined contribution of the two BSM particles to the one-loop beta function of the Higgs quartic coupling is given by
\begin{align}
    (4\pi)^2\Delta\beta_\lambda =4\lambda y_\Psi^2-2y_\Psi^4+\frac{\kappa^2}{2}.
    \label{eq:beta_lambda_fermion_scalar}
\end{align}
In the following, we restrict ourselves to the mass hierarchy $M_\Psi<M_S$, allowing the fermion to drive the Higgs quartic coupling towards negative values before the stabilizing contribution of the scalar enters its RG evolution. 

For this model, the condition determining $h_{\rm max}$ in Eq.~\eqref{eq:hmax_refined_instability} takes the form
\begin{align}
    h_{\rm max}^2 =e^{-3/2}h_I^2(\mu_*) \left(1+\frac{2M_\Psi^2}{y_\Psi^2h_{\rm max}^2}\right)^{-C_\Psi} \left(1+\frac{2M_S^2}{\kappa h_{\rm max}^2}\right)^{-C_S},
    \label{eq:hmax_fermion_scalar}
\end{align}
where
\begin{align}
    C_\Psi=\frac{-y_\Psi^4}{\displaystyle\sum_k n_k\gamma_k^2},  \qquad C_S=\frac{\kappa^2/4}{\displaystyle\sum_k n_k\gamma_k^2},
\end{align}
and all running couplings are evaluated at the renormalization scale $\mu_*$, determined through
\begin{align}
    \mu_*=\max\left[h_I(\mu_*),M_\Psi,M_S\right].
    \label{eq:mu_star_fermion_scalar}
\end{align}
For $\sum_k n_k\gamma_k^2<0$, we have $C_\Psi>0$ and $C_S<0$. While the presence of a field-independent fermion mass thus tends to lower $h_{\rm max}$ for given values of $h_I(\mu_*)$ and the running couplings, the field-independent scalar mass tends to increase it.

The explicit threshold contributions to the metastability bound likewise enter with opposite signs. Specializing Eq.~\eqref{eq:mh2bound_threshold} to the present model, we obtain
\begin{align}
    F_{\rm max} =&-\frac{2h_{\rm max}^2}{(4\pi)^2}\sum_k n_k\gamma_k^2 -\frac{4M_\Psi^2y_\Psi^2}{(4\pi)^2}  \ln\left(1+\frac{y_\Psi^2h_{\rm max}^2}{2M_\Psi^2}\right) +\frac{M_S^2\kappa}{(4\pi)^2}  \ln\left(1+\frac{\kappa h_{\rm max}^2}{2M_S^2}\right).
    \label{eq:mh2bound_fermion_scalar}
\end{align}
As discussed in Sec.~\ref{sec:threshold_bound}, the factor of $M_S^2$ in the last term of Eq.~\eqref{eq:mh2bound_fermion_scalar} does not imply that increasing $M_S$ can render the bound arbitrarily weak. For $M_S^2\gg\kappa h_{\rm max}^2/2$, the leading term in the expansion of the logarithm cancels the scalar contribution to the first term. In this limit, we can integrate out the scalar, whose leading contribution to the Higgs potential beyond the quartic term is proportional to $\kappa^3 h^6/M_S^2$ (see Appendix~\ref{sec:bound_scale_dependence}).

\begin{figure}[t]
    \centering
    \includegraphics[width=0.9\linewidth]{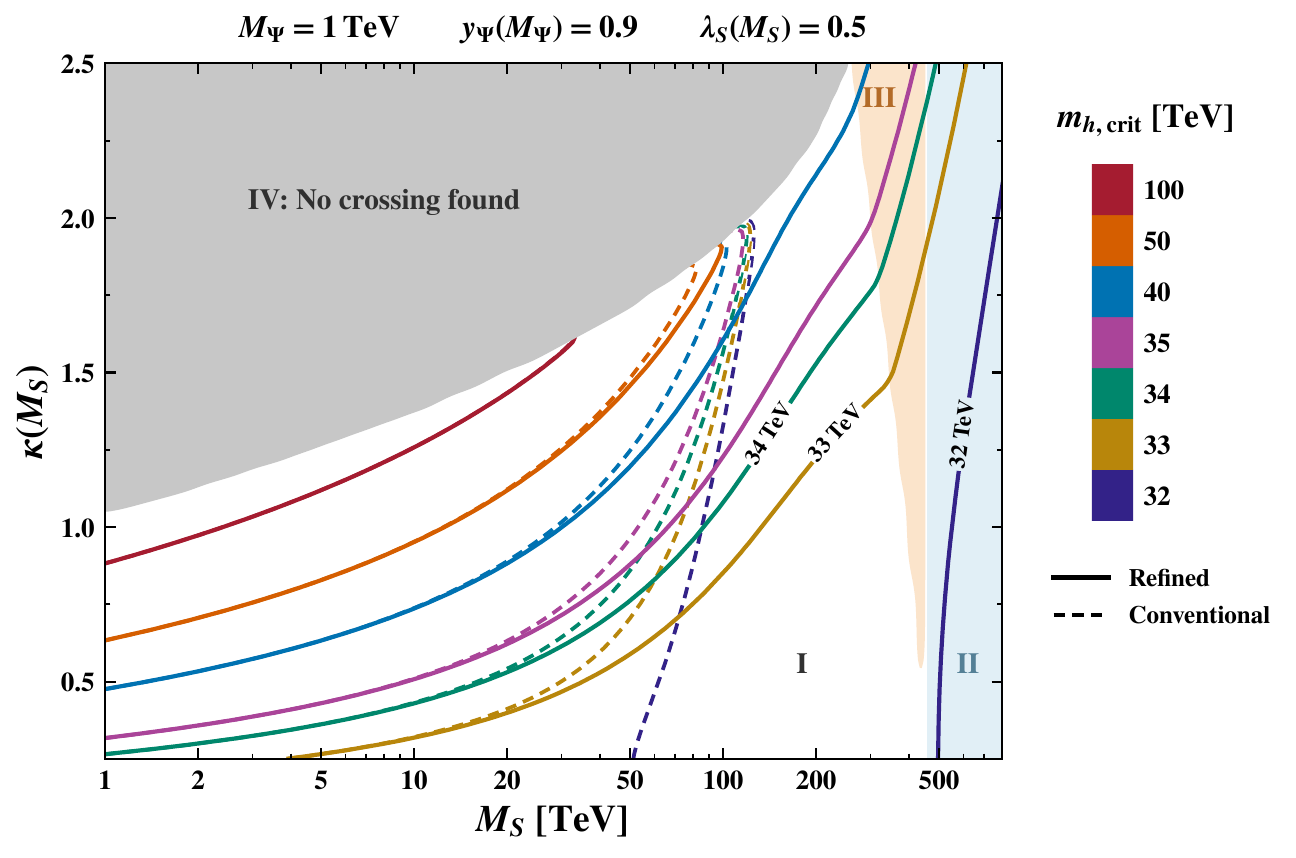}
    \caption{Contours of the critical Higgs mass $m_{h,\rm crit}$ in the $(M_S,\kappa(M_S))$ plane for fixed $M_\Psi=1\,{\rm TeV}$, $y_\Psi(M_\Psi)=0.9$ and $\lambda_S(M_S)=0.5$. Solid and dashed curves denote the refined and conventional metastability bounds, respectively, obtained using identical input parameters and RG evolution. Regions I and II correspond to a conventional instability scale above and below the scalar mass threshold, respectively, while in region III the conventional effective quartic coupling jumps from positive to negative values at $M_S$. In the grey region (IV), the refined calculation reaches the perturbativity cutoff before identifying an instability. In the limit $\kappa\to 0$, the instability scale and the conventional upper bound on the Higgs mass are $\mu_I=457.5\,{\rm TeV}$ and $m_{h,\rm crit}^{\rm conv}=32.07\,{\rm TeV}$, respectively. Towards the right edge of the plot, our prescription becomes increasingly sensitive to neglected higher-order loop terms due to the increasing hierarchy between $h_{\rm max}$ and $M_S$.}
    \label{fig:Benchmark_Converged_contours}
\end{figure}
\begin{figure}[t!]
    \centering
    \includegraphics[width=0.95\linewidth]{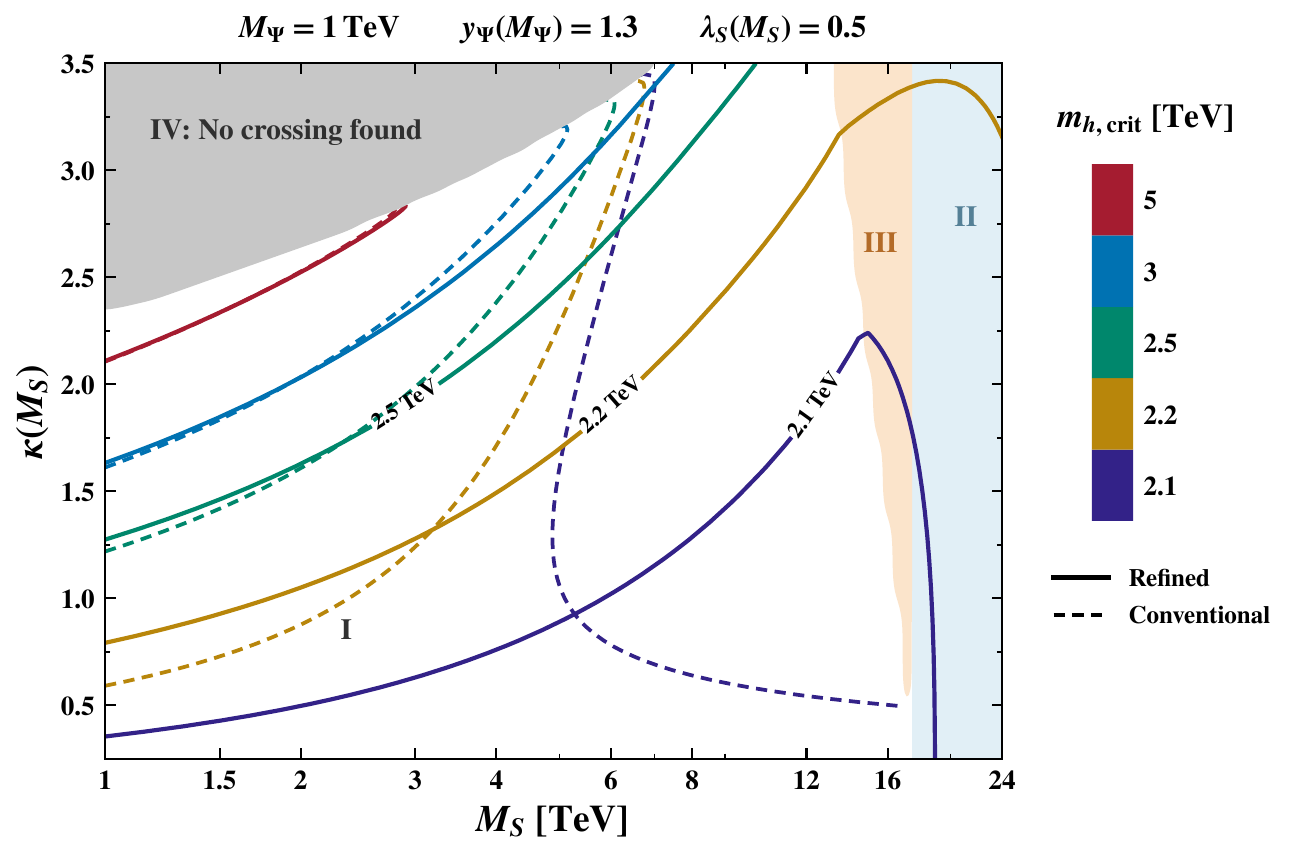}
    \caption{
    Same as Fig.~\ref{fig:Benchmark_Converged_contours},
                but for $y_\Psi(M_\Psi)=1.3$, illustrating the convergence
                of the refined and conventional bounds for sufficiently
                small scalar masses. The instability scale and the conventional upper bound on the Higgs mass in the limit $\kappa \to 0$
    are $\mu_I=17.44\,{\rm TeV}$ and $m_{h,\rm crit}^{\rm conv}=2.150\,{\rm TeV}$, respectively.}
    \label{fig:BenchmarkA_contours}
\end{figure}

\begin{figure}[t!]
    \centering
    \includegraphics[width=0.95\linewidth]{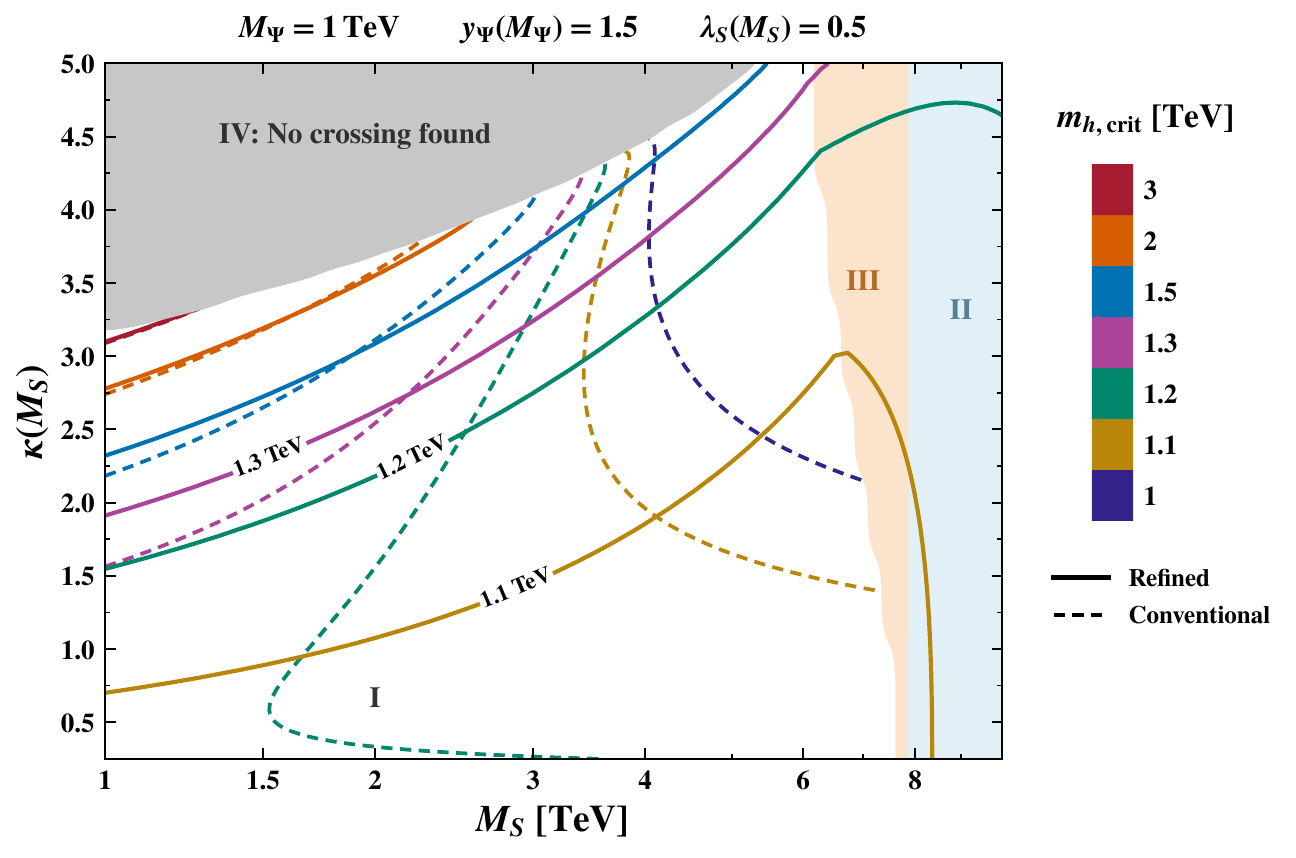}
    \caption{Same as Fig.~\ref{fig:Benchmark_Converged_contours}, but for $y_\Psi(M_\Psi)=1.5$. In the limit $\kappa\to 0$, the instability scale and the conventional upper bound on the Higgs mass are $\mu_I=7.742\,{\rm TeV}$ and $m_{h,\rm crit}^{\rm conv}=1.204\,{\rm TeV}$, respectively.}
    \label{fig:Benchmark_y1p5_contours}
\end{figure}

In Figs.~\ref{fig:Benchmark_Converged_contours},~\ref{fig:BenchmarkA_contours} and~\ref{fig:Benchmark_y1p5_contours}, we compare the refined and conventional metastability bounds throughout the $(M_S,\kappa(M_S))$ parameter space for $y_\Psi(M_\Psi)=\{0.9,1.3,1.5\}$, fixing $M_\Psi=1\,{\rm TeV}$. We furthermore fix $\lambda_S(M_S)=0.5$, finding only a subdominant numerical dependence on this parameter as anticipated. 

\textbf{Region I.} For $M_\Psi<M_S<\mu_I$, both prescriptions employ the same renormalization scale $\mu_*=\mu_I$, such that the difference between the two bounds arises entirely from the field-independent contributions to the particle masses in the Coleman--Weinberg potential. As expected from Eq.~\eqref{eq:beta_lambda_fermion_scalar}, the metastability bound becomes weaker for larger portal couplings and smaller scalar masses. Indeed, decreasing $M_S$ increases the range of scales over which the scalar counteracts the destabilizing effect of the fermion. For sufficiently large values of $\kappa$, we no longer find an instability before reaching our perturbativity cutoff of $4\pi$, corresponding to region IV in all three figures.

To understand the relative positions of the refined and conventional metastability contours, note that, upon factoring out $h_{\rm max}^2$ in Eq.~\eqref{eq:mh2bound_fermion_scalar}, the explicit dependence on the field-independent particle masses in Eqs.~\eqref{eq:hmax_fermion_scalar} and~\eqref{eq:mh2bound_fermion_scalar} enters only through the ratios $M_\Psi^2/h_{\rm max}^2$ and $M_S^2/h_{\rm max}^2$. Thus, besides directly suppressing the scalar threshold correction, decreasing $M_S$ suppresses both threshold corrections through the increase in $h_{\rm max}$ resulting from the stabilizing effect of the scalar. This explains the particularly good agreement between the two prescriptions for relatively weak metastability bounds, despite keeping both the mass and the Yukawa coupling of the fermion fixed.

The effects of the threshold terms are thus most prominent in regimes with a stronger metastability bound. Consider, for instance, the refined and conventional contours corresponding to $m_{h,\rm crit}=2.2\,{\rm TeV}$ in Fig.~\ref{fig:BenchmarkA_contours}. For small scalar masses, the fermionic threshold correction dominates, requiring a larger portal coupling to obtain the same metastability bound as in the conventional analysis. Increasing $M_S$, however, enhances the relative importance of the scalar threshold correction. Indeed, comparing the last two terms in Eq.~\eqref{eq:mh2bound_fermion_scalar} and neglecting the difference between the logarithmic factors for a rough estimate, we expect the two contributions to cancel for
\begin{align}
    M_S\sim\frac{2y_\Psi}{\sqrt{\kappa}}M_\Psi .
\end{align}
The agreement between the two prescriptions at the crossing of the contours can thus be understood as arising from a cancellation between two individually sizeable threshold effects. Determining the precise position of the crossing furthermore requires taking into account the shift in $h_{\rm max}$. For even larger scalar masses, the scalar threshold correction dominates, giving rise to a weaker metastability bound than suggested by the conventional analysis.

\textbf{Region II.} For $M_\Psi<\mu_I<M_S$, the instability develops already in the EFT containing only the additional fermion. Since we keep both $M_\Psi$ and $y_\Psi(M_\Psi)$ fixed in each of our benchmarks, the conventional analysis thus yields the same metastability bound throughout this region, irrespective of the scalar mass and portal coupling.

In our refined analysis, on the other hand, the scalar still contributes to the effective potential. Since increasing $M_S$ suppresses the stabilizing effect of the scalar, we expect the portal coupling required to obtain a given bound to increase with $M_S$. We observe precisely this behavior in Figs.~\ref{fig:BenchmarkA_contours} and~\ref{fig:Benchmark_y1p5_contours}, with contours of constant $m_{h,\rm crit}$ growing up to a maximum of $\kappa(M_S)$, beyond which the required portal coupling decreases.

Recall, however, that in region II $\mu_*=M_S$ according to Eq.~\eqref{eq:mu_star_fermion_scalar}. Increasing $M_S$ thus also raises the scale at which we evaluate the contributions of the lighter particles. To understand why this can become problematic, consider the limit $M_S\gg h_{\rm max}$. Since in our benchmarks we furthermore have $M_\Psi=1\,{\rm TeV}\ll M_S$ in this regime, the masses of the lighter particles at $h=h_{\rm max}$ are generically much smaller than the renormalization scale, giving rise to large logarithms in the effective potential. At the same time, the effect of the scalar on the metastability bound becomes increasingly suppressed. Consequently, even a small residual scale dependence of the contributions of the lighter particles, which would be compensated by higher-order corrections, can dominate the variation of the bound with $M_S$. The position and even the existence of these maxima are therefore sensitive to higher-order corrections. This illustrates the importance of integrating out particles with masses parametrically larger than $h_{\rm max}$ and incorporating their effects through the matching conditions and higher-dimensional operators of the resulting EFT. For a discussion of the residual renormalization-scale dependence and the importance of higher-order corrections, see Appendix~\ref{sec:two-loop}.

\textbf{Region III.} In Figs.~\ref{fig:BenchmarkA_contours} and~\ref{fig:Benchmark_y1p5_contours}, regions I and II are separated by an extended region of parameter space in which neither EFT admits a self-consistent solution of $\lambda_h(\mu_I)=0$ in the vicinity of the scalar mass threshold. The origin of this behavior lies in the distinction between the running Higgs quartic coupling $\lambda$ and the effective quartic coupling $\lambda_h$ entering our definition of the instability scale.

Recall that, while our matching conditions imply $\lambda(M_S^+)=\lambda(M_S^-)$, the scalar contributes to the finite one-loop corrections to the Higgs quartic coupling only above its mass threshold. We thus have
\begin{align}
    \lambda_h(M_S^+)-\lambda_h(M_S^-)
    =\frac{\kappa^2(M_S)}{4(4\pi)^2}
    \left[\ln\left(\frac{\kappa(M_S)}{2}\right)-\frac{3}{2}\right].
    \label{eq:lambda_h_scalar_threshold}
\end{align}
For $0<\kappa(M_S)<2e^{3/2}$, which encompasses the entire range of portal couplings considered here, this contribution is negative. Thus, while the scalar contributes positively to the beta function of the Higgs quartic coupling, its inclusion in the large-field approximation of the Coleman--Weinberg potential lowers the effective quartic coupling at the matching scale.

If the fermion has already driven the effective quartic coupling sufficiently close to zero by the time the scalar mass threshold is reached, we can consequently encounter the situation
\begin{align}
    \lambda_h(M_S^-)>0>\lambda_h(M_S^+).
\end{align}
The effective quartic coupling thus changes sign without passing through zero. In this case, we can identify the onset of the instability, but cannot associate with it an instability scale as defined in the derivation of the conventional metastability bound.

It is precisely in this regime that the distinction between the reference instability field and the renormalization scale introduced in Sec.~\ref{sec:refined_instability} becomes particularly useful. For $\sum_k n_k\gamma_k^2<0$, the negativity of $\lambda_h(M_S^+)$ implies through Eq.~\eqref{eq:reference_instability} that $h_I(M_S)<M_S$, such that, as in region II, $\mu_*=M_S$. We can thus determine $h_{\rm max}$ and the corresponding metastability bound using Eqs.~\eqref{eq:hmax_fermion_scalar} and~\eqref{eq:mh2bound_fermion_scalar}, allowing us to follow the refined metastability contours continuously across region III.

The kink in the contours at the boundary between regions I and III can be traced back to the change in our choice of renormalization scale from $\mu_*=\mu_I$ to $\mu_*=M_S$. While $\mu_*$ is continuous across this boundary, the same is not necessarily true for its derivative with respect to $M_S$. The subsequent decrease in $\kappa(M_S)$ with increasing $M_S$ suggests that, as in region II, the residual scale dependence of the contribution of the lighter particles becomes comparable to the effect of the scalar. Indeed, since $\mu_*=M_S$ throughout both regions II and III, there is no reason for the residual scale dependence to become relevant only once the scalar mass exceeds the conventional instability scale.

\section{Conclusions}

The observation that the metastability of the electroweak vacuum imposes an upper bound on the Higgs mass has motivated various approaches to the hierarchy problem. In order for this bound to account for the observed value of the Higgs mass, the instability scale needs to be lowered sufficiently close to the electroweak scale. An interesting consequence of this requirement is that the field values relevant for the derivation of the bound can become comparable to the masses of the very particles responsible for lowering the instability scale. In this regime, one of the central assumptions underlying the conventional derivation of the metastability bound, the dominance of the Higgs-induced contributions to the particle masses, is no longer necessarily justified.

In this work, we have refined the derivation of the Higgs mass metastability bound to account for the presence of such mass thresholds. To this end, we first derived a general expression for the bound in terms of field derivatives of the effective Higgs quartic coupling, allowing for an arbitrary field dependence of the radiative corrections to the Higgs potential. For particle spectra of the form $m_k^2=M_k^2+\gamma_k h^2$, we found that the field-independent contributions to the particle masses affect the metastability bound in two ways. Besides modifying the field value at which the electroweak minimum merges with the adjacent maximum of the potential, they give rise to an explicit contribution to the bound itself.

For additional fermions with sufficiently large Yukawa couplings, both effects lower the upper bound on the Higgs mass. Remarkably, substantial corrections arise even when the instability scale lies above the fermion mass threshold, such that the conventional and refined prescriptions employ the same renormalization scale. To understand why, recall that the critical field value is already smaller than the instability scale in the absence of mass thresholds. Taking into account the field-independent contribution to the fermion mass further lowers the Higgs background required for the fermion to attain a given mass, thus enhancing the relative importance of this contribution at the critical field value.

In our numerical analysis of a simple extension of the SM by a singlet Dirac fermion, we identified regions of parameter space in which taking into account the field-independent fermion mass lowers the critical Higgs mass by more than an order of magnitude. Of particular interest in the context of the hierarchy problem, we find that the resulting upper bound on the Higgs mass can lie considerably below the mass of the fermion responsible for the instability. The strongest reductions arise from a substantial cancellation between the two contributions to the bound, rendering their precise magnitude particularly sensitive to higher-order corrections.

The simultaneous presence of fermionic and bosonic mass thresholds gives rise to a considerably richer behavior. While additional scalars can counteract the destabilizing effect of the fermions through their contribution to the RG evolution of the Higgs quartic coupling, the relative importance of the two threshold corrections furthermore depends on the masses of the two particle species. As a consequence, we find regimes in which the conventional analysis overestimates the critical Higgs mass as well as regimes in which it underestimates it. Interestingly, even good agreement between the two prescriptions can arise from a cancellation between two individually sizeable threshold corrections.

An additional subtlety arises if the fermion has already driven the effective Higgs quartic coupling sufficiently close to zero by the time the scalar mass threshold is reached. In this case, the finite contribution of the scalar to the effective quartic coupling entering the conventional definition of the instability scale can cause the latter coupling to change sign across the threshold without passing through zero. Our refined analysis allows us to determine a metastability bound even in the absence of a well-defined conventional instability scale. Conversely, for scalar masses sufficiently far above the critical field value, the scalar threshold correction becomes increasingly suppressed, while the logarithms associated with the lighter particles become increasingly large. A precise determination of the bound in this regime would require integrating out the scalar, taking into account its contributions to higher-dimensional operators in the Higgs potential.

Our results are particularly relevant for attempts to simultaneously explain the smallness of the Higgs mass and the metastability of the electroweak vacuum. Indeed, the requirement of a sufficiently strong metastability bound favors precisely the regime in which the conventional derivation of the bound becomes increasingly unreliable. The observation that fermion threshold effects can substantially strengthen the bound thus motivates revisiting the regions of parameter space compatible with experimental constraints and a sufficiently long-lived electroweak vacuum in concrete realizations of this approach to the hierarchy problem. Of particular interest in this context would be to establish how close to the observed Higgs mass the metastability bound can be lowered once both threshold effects and the leading higher-order corrections are taken into account.

\section*{Acknowledgments}
TS acknowledges financial support from the Spanish Research Agency (Agencia Estatal de Investigaci\'on) through the grant IFT Centro de Excelencia Severo
Ochoa No CEX2020-001007-S and PID2022-137127NBI00 funded by MCIN/AEI/10.13039/501100011033/FEDER, UE. TS also acknowledges financial support by the Spanish Research Agency (Agencia Estatal de Investigaci\'on) through grant PID2025-172338NB-I00, funded by MICIU/AEI/\allowbreak 10.13039/\allowbreak 501100011033 and by ERDF, EU. This project has received funding from the European Union's Horizon Europe programme under the Marie Sk{\l}odowska-Curie Actions Staff Exchanges grant agreement No.~101086085 (ASYMMETRY). PF acknowledges support by the Universidad Nacional Autónoma de México Postdoctoral Program DGAPA-UNAM.
The views and opinions expressed in this publication are those of the authors and do not necessarily reflect those of the funding agencies.

\appendix

\section{Relation to the Higgs quartic beta function}
To understand the physical implications of our results, we have repeatedly made use of the relation between the quantity $2/(4\pi)^2\sum_k n_k\gamma_k^2$ and the beta function of the Higgs quartic coupling. In the following, we derive this relation at one-loop order and discuss under which conditions the contribution proportional to the Higgs anomalous dimension can be neglected. 

\subsection{General one-loop relation}
\label{sec:quartic_beta_relation}

To derive this relation, we make use of the renormalization-group invariance of the effective potential, as expressed through the Callan--Symanzik equation~\cite{Ford:1992rg,Martin:2001vx},
\begin{align}
    \left[\mu\frac{\partial}{\partial\mu} +\sum_p\beta_p\frac{\partial}{\partial p}  -\gamma_H h\frac{\partial}{\partial h} \right]V_{\rm eff}(\mu,h)=0 ,
\end{align}
where $p$ runs over all parameters of the theory, including the dimensionful ones, and $\beta_p\equiv\mu\,dp/d\mu$. We define the anomalous dimension of the Higgs field through $\mu\,dh/d\mu=-\gamma_H h$.

Expanding the effective potential, the beta functions and the anomalous dimension in loop orders,
\begin{align}
    V_{\rm eff}&=V^{(0)}+V^{(1)}+V^{(2)}+\cdots,\\
    \beta_p&=\beta_p^{(1)}+\beta_p^{(2)}+\cdots,\\
    \gamma_H&=\gamma_H^{(1)}+\gamma_H^{(2)}+\cdots,
\end{align}
where $V^{(0)}$ denotes the tree-level potential and the superscripts indicate the respective loop orders, the one-loop contribution to the Callan--Symanzik equation takes the form
\begin{align}
    \mu\frac{\partial V^{(1)}}{\partial\mu}  +\sum_p\beta_p^{(1)}\frac{\partial V^{(0)}}{\partial p} -\gamma_H^{(1)}h\frac{\partial V^{(0)}}{\partial h} =0 .
    \label{eq:CS_one_loop}
\end{align}
For a particle spectrum of the form $m_k^2(\mu,h)=M_k^2+\gamma_k(\mu)h^2$, the explicit scale dependence of the one-loop effective potential in Eq.~\eqref{eq:Veff_threshold} is given by
\begin{align}
    \mu\frac{\partial V^{(1)}}{\partial\mu} =&-\frac{1}{2(4\pi)^2}\sum_k n_k (M_k^2+\gamma_k h^2)^2 \nonumber\\
    =&-\frac{1}{2(4\pi)^2}\sum_k n_k M_k^4 -\frac{h^2}{(4\pi)^2}\sum_k n_k M_k^2\gamma_k -\frac{h^4}{2(4\pi)^2}\sum_k n_k\gamma_k^2 .
\end{align}
Note that the field-independent particle masses only enter the contributions proportional to $h^0$ and $h^2$. Thus, even though their presence gives rise to a more involved field dependence of the effective potential, the explicit scale dependence of its quartic contribution takes the same form as in the large-field limit.

Evaluating the remaining terms in Eq.~\eqref{eq:CS_one_loop} for the tree-level potential
\begin{align}
    V^{(0)}(\mu,h) =V_{\rm tree}(\mu,0)-\frac{m^2(\mu)}{4}h^2 +\frac{\lambda(\mu)}{4}h^4 ,
\end{align}
we can identify the terms proportional to $h^4$ in the Callan--Symanzik equation with
\begin{align}
    -\frac{h^4}{2(4\pi)^2}\sum_k n_k\gamma_k^2 +\frac{\beta_\lambda^{(1)}}{4}h^4 -\gamma_H^{(1)}\lambda h^4 = 0 .
\end{align}
This yields the one-loop relation
\begin{align}
    \frac{2}{(4\pi)^2}\sum_k n_k\gamma_k^2 =\beta_\lambda^{(1)}-4\gamma_H^{(1)}\lambda ,
    \label{eq:quartic_beta_mass_threshold}
\end{align}
which, for the class of particle spectra considered here, holds independently of the relative importance of the field-independent and Higgs-induced contributions to the particle masses.

Since in general both terms on the right-hand side of Eq.~\eqref{eq:quartic_beta_mass_threshold} are of one-loop order, it is not immediately obvious under which conditions we can identify its left-hand side with the beta function of the Higgs quartic coupling. As we will discuss in the following, this identification is particularly well motivated in the vicinity of the instability scale.

\subsection{Power counting near the instability scale}
\label{sec:power_counting}

To understand under which conditions we can neglect 
the anomalous-dimension contribution in Eq.~\eqref{eq:quartic_beta_mass_threshold}, recall that the one-loop-improved instability scale $\mu_I$ is defined through $\lambda_h(\mu_I)=0$. This implies that
\begin{align}
    \lambda(\mu_I)=-\Delta\lambda_{\rm n\ell}(\mu_I) =-\frac{1}{(4\pi)^2}\sum_k n_k\gamma_k^2(\mu_I) \left[\ln\left(\gamma_k(\mu_I)\right)- d_k\right].
    \label{eq:lambda_mu_I}
\end{align}
In the absence of large logarithms, the running quartic at $\mu_I$ is thus effectively of one-loop order. The same is true in the vicinity of this scale, as can be seen by expanding the running quartic around $\mu_I$,
\begin{align}
    \lambda(\mu) =-\Delta\lambda_{\rm n\ell}(\mu_I) +\beta_\lambda^{(1)}(\mu_I) \ln\left(\frac{\mu}{\mu_I}\right) +\mathcal{O}(\text{two-loop}).
\end{align}
As long as we remain within the same EFT and $\ln(\mu/\mu_I)$ is of order unity or smaller, both leading contributions are of one-loop order. The term proportional to the anomalous dimension in Eq.~\eqref{eq:quartic_beta_mass_threshold} is therefore suppressed by an additional loop factor, such that
\begin{align}
    \frac{2}{(4\pi)^2}\sum_k n_k\gamma_k^2 =\beta_\lambda+\mathcal{O}(\text{two-loop}).
    \label{eq:quartic_beta_large_h_approx}
\end{align}
It remains to establish to what extent this argument applies in the presence of relevant mass thresholds. Recall that our refined prescription for choosing the renormalization scale, Eq.~\eqref{eq:refined_RG_scale}, distinguishes between two regimes. If the reference instability field determines the renormalization scale, i.e., $\mu_*=h_I(\mu_*)=\mu_I$, the above argument remains unchanged. If, on the other hand, the renormalization scale is set by a BSM mass threshold, $\mu_*=M_*$, we instead obtain from our definition of $h_I(\mu)$ in Eq.~\eqref{eq:reference_instability}
\begin{align}
    \lambda(M_*) =-\frac{1}{(4\pi)^2}\sum_k n_k\gamma_k^2(M_*) \left[ \ln\left(\gamma_k(M_*)\right) +2\ln\left(\frac{h_I(M_*)}{M_*}\right) -d_k \right].
    \label{eq:lambda_Mstar_hI}
\end{align}
The difference with respect to Eq.~\eqref{eq:lambda_mu_I} lies in the additional logarithm of $h_I(M_*)/M_*$. Provided that
\begin{align}
    \left|\ln\left(\frac{h_I(M_*)}{M_*}\right)\right| \lesssim\mathcal{O}(1),
\end{align}
the running quartic remains effectively of one-loop order, and the approximation in Eq.~\eqref{eq:quartic_beta_large_h_approx} is still justified. Note, however, that our prescription for choosing the renormalization scale only implies $h_I(M_*)\leq M_*$, and thus does not exclude the possibility of a large logarithm.

In particular, for $h_I(M_*)\ll M_*$, the contribution proportional to the anomalous dimension in Eq.~\eqref{eq:quartic_beta_mass_threshold} is no longer necessarily suppressed by an additional loop factor. While this has no direct impact on our analytical expressions for the refined metastability bound, it limits the range of applicability of their interpretation in terms of the beta function of the Higgs quartic coupling.

\section{Range of validity of the one-loop analysis}
\label{sec:two-loop}

The presence of several mass thresholds can limit the range of applicability of our one-loop analysis. This does not pose a fundamental problem, as particles with masses parametrically larger than the field values relevant for the determination of the metastability bound can be integrated out, incorporating their effects through the matching conditions and higher-dimensional operators of the resulting EFT. It is, however, important to understand when such a treatment becomes necessary. Indeed, as the hierarchy between the particle masses increases, the effect of the heavier particles on the metastability bound becomes increasingly suppressed, while choosing the renormalization scale to coincide with the largest of these masses enhances the logarithms arising from the lighter particles. In the following, we investigate under which conditions higher-order corrections can thus become comparable to either the bound itself or its variation with the masses of the heavier particles.

\subsection{Perturbative expansion and residual scale dependence}
\label{sec:bound_logarithms}

Recall from Appendix~\ref{sec:power_counting} that, in the vicinity of the instability scale and in the absence of large logarithms, the running Higgs quartic coupling is effectively of one-loop order. Denoting by $g$ a characteristic gauge or Yukawa coupling, we thus expect, in the absence of substantial cancellations between the contributions to the metastability bound,
\begin{align}
    F_{\rm max}\sim\frac{g^4}{(4\pi)^2}h_{\rm max}^2 , \qquad
    \frac{|\delta F_{\rm max}|}{F_{\rm max}}\sim\frac{g^2}{(4\pi)^2} ,
\end{align}
where $\delta F_{\rm max}$ denotes the correction due to the two-loop effective potential.

In the presence of several mass thresholds, however, it may be impossible to choose a single renormalization scale for which all logarithms entering the effective potential are small. Consider, for instance, a particle with $m_i^2(h)=\gamma_i h^2$, where $\gamma_i\sim g^2$. If we choose the renormalization scale to coincide with the mass of a much heavier particle, $\mu_*=M_*\gg\sqrt{\gamma_i}h_{\rm max}$, the contribution of the lighter particle to the one-loop effective potential contains a large logarithm of $\gamma_i h_{\rm max}^2/M_*^2$. While each additional loop order introduces a suppression by a factor of $g^2/(4\pi)^2$, the leading logarithmic contribution furthermore contains an additional power of this logarithm. The expansion parameter governing the relative importance of successive leading logarithms is thus given by
\begin{align}
    \frac{g^2}{(4\pi)^2}
    \left|\ln\left(\frac{\gamma_i h_{\rm max}^2}{M_*^2}\right)\right| .
\end{align}
Note that, although the field derivatives entering Eq.~\eqref{eq:masterm} eliminate the explicit dependence on the renormalization scale of the one-loop logarithms, the latter enter already at leading order in the determination of $h_{\rm max}$ through Eq.~\eqref{eq:hmaxbeautiful}.

To assess the importance of higher-order corrections through the dependence of the metastability bound on our choice of renormalization scale, we first need to account for the running of the quantity we aim to constrain. Indeed, as follows from our definition of $m_h^2$ in Eq.~\eqref{eq:master_mh2} and the Callan--Symanzik equation, its scale dependence within a given EFT arises entirely from the normalization of the Higgs field. The same is thus true for its upper bound,
\begin{align}
    \mu\frac{dF_{\rm max}}{d\mu}=2\gamma_H F_{\rm max} .
    \label{eq:RG_Fmax}
\end{align}
In the following, we refer to the scale dependence remaining upon expressing the bound in a common Higgs field normalization as the residual scale dependence. For the one-loop effective potential considered here, this dependence arises at two-loop order.

In the vicinity of the turning points of the metastability contours in Figs.~\ref{fig:BenchmarkA_contours} and~\ref{fig:Benchmark_y1p5_contours}, the running in Eq.~\eqref{eq:RG_Fmax} gives rise to only a small change in the critical Higgs mass. To understand the behavior of these contours, however, the relevant question is how this change, as well as that due to the residual scale dependence, compares with the change in the bound induced by increasing the scalar mass at fixed portal coupling. As the scalar decouples, the latter becomes increasingly small.

\subsection{Origin of the turning points in the metastability contours}
\label{sec:bound_scale_dependence}

Consider, for instance, the contours corresponding to $m_{h,\rm crit}=2.2\,{\rm TeV}$ in Fig.~\ref{fig:BenchmarkA_contours} and $m_{h,\rm crit}=1.2\,{\rm TeV}$ in Fig.~\ref{fig:Benchmark_y1p5_contours}. Since increasing $M_S$ suppresses the stabilizing effect of the scalar, we would expect that a constant metastability bound would require a larger $\kappa$ for a larger $M_S$. While we indeed observe this behavior for sufficiently small scalar masses, both contours exhibit a maximum in region II, beyond which the required portal coupling decreases with increasing $M_S$.

To understand the origin of this behavior, recall that in regions II and III we evaluate the effective potential at the renormalization scale $\mu_*=M_S$. Increasing the scalar mass thus also raises the scale at which we evaluate the contributions of the lighter particles. To distinguish these two effects, it is useful to decompose the function $F(h)$ introduced in Eq.~\eqref{eq:master_F} according to
\begin{align}
    F(h)=F_0(h)+\Delta F(h) ,
\end{align}
where $F_0(h)$ denotes the corresponding function in the model containing only the additional fermion and $\Delta F(h)$ the contribution of the scalar. We first consider the dependence of the metastability bound on $M_S$ and $\kappa$ for fixed $F_0(h)$.

In the limit $M_S^2\gg\kappa h^2/2$, we can expand the scalar contribution to the Coleman--Weinberg potential in powers of $\kappa h^2/(2M_S^2)$. The term proportional to $h^2$ is absorbed into our definition of $m_h^2$, while the coefficient of the term proportional to $h^4$ is proportional to $\ln(M_S^2/\mu^2)$ and thus vanishes at the matching scale $\mu=M_S$. The leading contribution of the scalar to the metastability bound consequently arises from the dimension-six operator in the Higgs potential. Using Eq.~\eqref{eq:master_F}, we find
\begin{align}
    \Delta V_S\supset\frac{\kappa^3 h^6}{96(4\pi)^2 M_S^2} , \qquad
    \Delta F(h)\simeq\frac{\kappa^3 h^4}{8(4\pi)^2 M_S^2} .
    \label{eq:heavy_scalar_F}
\end{align}
To leading order in $1/M_S^2$, the dependence of $F(h)$ on the scalar mass and portal coupling thus enters exclusively through the combination $\kappa^3/M_S^2$. For fixed $F_0(h)$, keeping this ratio constant consequently leaves both the position and the height of the maximum of $F(h)$ unchanged. In this limit, we therefore expect the contours of constant $m_{h,\rm crit}$ to follow
\begin{align}
    \kappa\propto M_S^{2/3} .
\end{align}
One might thus suspect that the turning points observed in Figs.~\ref{fig:BenchmarkA_contours} and~\ref{fig:Benchmark_y1p5_contours} arise from contributions of higher orders in the expansion in $1/M_S^2$. We can, however, establish the sign of the slope of the contours independently of this expansion. Indeed, evaluating the full one-loop contribution of the scalar to Eq.~\eqref{eq:master_F} at $\mu=M_S$, we obtain
\begin{align}
    \Delta F(h)=\frac{\kappa}{(4\pi)^2}
    \left[\left(M_S^2+\frac{\kappa}{2}h^2\right)
    \ln\left(1+\frac{\kappa h^2}{2M_S^2}\right)
    -\frac{\kappa}{2}h^2\right] .
    \label{eq:scalar_F_exact}
\end{align}
For positive $\kappa$ and nonvanishing $h$, we thus find
\begin{align}
    \frac{\partial\Delta F(h)}{\partial M_S^2}
    &=\frac{\kappa}{(4\pi)^2}
    \left[\ln\left(1+\frac{\kappa h^2}{2M_S^2}\right)
    -\frac{\kappa h^2}{2M_S^2}\right]<0 ,\\
    \frac{\partial\Delta F(h)}{\partial\kappa}
    &=\frac{1}{(4\pi)^2}
    \left[\left(M_S^2+\kappa h^2\right)
    \ln\left(1+\frac{\kappa h^2}{2M_S^2}\right)
    -\frac{\kappa h^2}{2}\right]>0 .
\end{align}
Increasing $M_S$ at fixed $\kappa$ thus lowers $F(h)$ for any given nonvanishing field value and, in particular, lowers its maximum. Conversely, increasing $\kappa$ raises the maximum of $F(h)$. For fixed contributions of the lighter particles, increasing the scalar mass therefore always requires an increase in the portal coupling to obtain the same metastability bound. We can thus already conclude that the turning points observed in Figs.~\ref{fig:BenchmarkA_contours} and~\ref{fig:Benchmark_y1p5_contours} must arise from the scale dependence of the contributions of the lighter particles. Indeed, recall that in regions II and III increasing $M_S$ simultaneously raises the renormalization scale at which we evaluate these contributions.

To understand under which conditions this effect can reverse the slope of the contours, consider a contour $(\kappa(M_S^2),M_S^2)$ of constant $m_{h,\rm crit}$, along which we have $dF_{\rm max}/dM_S^2=0$. Since $\partial_h F(h_{\rm max})=0$, the dependence of $h_{\rm max}$ on $M_S$ does not contribute to this derivative. Using $\mu_*=M_S$, we thus obtain
\begin{align}
    \frac{d\kappa}{dM_S^2}    =\left. \frac{\displaystyle -\frac{\partial\Delta F}{\partial M_S^2} -\frac{1}{2M_S^2}\frac{dF_0}{d\ln\mu}} {\displaystyle\frac{\partial\Delta F}{\partial\kappa}} \right|_{h=h_{\rm max},\,\mu=M_S} ,
    \label{eq:scalar_contour_slope}
\end{align}
where the scale derivative of $F_0$ is taken at fixed $h$ and includes the running of the parameters of the theory containing only the additional fermion.

The denominator and the first term in the numerator of Eq.~\eqref{eq:scalar_contour_slope} are both positive. If the contribution of the lighter particles increases with the renormalization scale, increasing $M_S$ thus has two competing effects on the metastability bound. Once the increase in $F_0$ compensates for the decrease in $\Delta F$, the portal coupling required to obtain a given bound reaches a stationary point. If the former effect dominates for even larger scalar masses, we need to decrease the portal coupling to compensate for the resulting increase in $F_{\rm max}$.

To understand how even a small residual scale dependence can give rise to such a behavior, consider increasing $M_S$ by a factor of order unity at fixed $\kappa(M_S)$. In the heavy-mass limit, the scalar contribution decreases as $1/M_S^2$, such that the resulting change in the bound is of the order of the scalar contribution itself. While the latter is suppressed relative to $F_0(h_{\rm max})$ by the hierarchy between $h_{\rm max}$ and $M_S$, the residual scale dependence of $F_0(h_{\rm max})$ is suppressed by an additional loop factor. The two effects can thus become comparable well before the logarithms associated with the lighter particles become sufficiently large to compromise the perturbative expansion of the bound itself. Thus, while the precise shape of the metastability contours can be sensitive to higher-order corrections, our prediction for the critical Higgs mass can remain perturbatively reliable, as even appreciable displacements of the contours correspond to only small changes in the critical Higgs mass owing to its weak dependence on the scalar mass in this regime.

Finally, recall that the distinction between regions II and III arises from the behavior of the conventional effective quartic coupling across the scalar mass threshold. Since $\mu_*=M_S$ in both regions, this distinction does not enter Eq.~\eqref{eq:scalar_contour_slope}. The same competition can thus also account for the decrease in $\kappa(M_S)$ observed in region III, even though the scalar mass is still below the instability scale of the corresponding fermion model.

\subsection{Sensitivity of the metastability bound to higher-order corrections}
\label{sec:fermion_perturbativity}

The estimate of the relative importance of higher-order corrections in Appendix~\ref{sec:bound_logarithms} relies on the absence of substantial cancellations between the contributions to $F_{\rm max}$. Recall, however, that for the additional fermion considered in Sec.~\ref{sec:Fermion_Example}, the positive contribution proportional to $y_\Psi^4h_{\rm max}^2$ in Eq.~\eqref{eq:mh2bound_fermion} is partially compensated by the negative contribution arising from its field-independent mass. Indeed, for $y_\Psi^2h_{\rm max}^2/(2M_\Psi^2)\ll 1$, the leading term in the expansion of the logarithm precisely cancels the former contribution. The very mechanism responsible for the particularly strong metastability bounds in Fig.~\ref{fig:fermion_metastability_reduction} can thus also enhance their sensitivity to higher-order corrections.

To assess the importance of this effect, consider a field-independent correction to $\bar{\lambda}_{\rm eff}$ of the size expected from the leading two-loop Yukawa contribution in the absence of large logarithms,
\begin{align}
    |\delta\bar{\lambda}_{\rm eff}|\sim\frac{y_\Psi^6(\mu_*)}{(4\pi)^4} .
\end{align}
Keeping the renormalization scale and the remaining parameters fixed, such a correction affects both the position and the height of the maximum of $F(h)$. As in Appendix~\ref{sec:bound_scale_dependence}, however, the shift in the position of a nondegenerate maximum affects its height only at second order in the perturbation. We thus obtain directly from Eq.~\eqref{eq:master_F}
\begin{align}
    \delta F_{\rm max}\simeq 2h_{\rm max}^2\delta\bar{\lambda}_{\rm eff} , \qquad
    \frac{|\delta F_{\rm max}|}{F_{\rm max}}
    \sim\frac{2y_\Psi^6(\mu_*)}{(4\pi)^4}
    \frac{h_{\rm max}^2}{F_{\rm max}} .
    \label{eq:fermion_relative_correction}
\end{align}
The sensitivity of the bound to a correction of the assumed size thus depends on the extent to which the cancellation suppresses $F_{\rm max}$ relative to $h_{\rm max}^2$. Note, however, that this cancellation only affects the contribution of the additional fermion. Since the SM contribution to $F_{\rm max}$ is dominated by the top quark at the scales of interest, it is positive and proportional to $h_{\rm max}^2$. The SM particles thus mitigate the enhancement of the relative importance of higher-order corrections precisely in the regime in which the contribution of the additional fermion is most strongly suppressed.

It is important to distinguish the sensitivity of the metastability bound to a correction to the effective quartic coupling from the actual size of the two-loop correction to the bound. To understand why, consider again the limit $y_\Psi^2h_{\rm max}^2/(2M_\Psi^2)\ll 1$, in which we can integrate out the additional fermion. The field-independent correction to the quartic coupling then enters the matching condition for $\lambda$ at $M_\Psi$. For fixed low-energy parameters, its contribution to the effective potential can thus be compensated by the corresponding correction to the running quartic coupling in the full theory. The leading contribution to the Higgs potential beyond the quartic term is proportional to $h^6/M_\Psi^2$ at both one- and two-loop order, such that their ratio need not exhibit the enhancement suggested by Eq.~\eqref{eq:fermion_relative_correction}.

Determining the actual size of the higher-order corrections to the strongest bounds in Fig.~\ref{fig:fermion_metastability_reduction} would therefore require a consistent treatment of both the two-loop effective potential and the matching conditions at the fermion mass threshold.

\section{Beta functions and matching conditions}
\label{sec:beta_functions_matching}

In our numerical analysis, we evolve the dimensionless couplings of the respective models at two-loop order, taking into account the matching corrections at the BSM mass thresholds. To give the explicit expressions for the beta functions used in this analysis, we write
\begin{align}
    \beta_p\equiv\mu\frac{dp}{d\mu}=\beta_p^{(1)}+\beta_p^{(2)}+\cdots ,
\end{align}
where the superscripts denote the respective loop orders and each contribution includes its corresponding loop factor. We neglect all SM Yukawa couplings except that of the top quark and treat the BSM mass thresholds as fixed input parameters. We denote the limiting values of a coupling at a given threshold $M$ in the EFTs above and below that threshold by $p(M^+)$ and $p(M^-)$, respectively.

\subsection{Standard Model}

The RG evolution below the first BSM mass threshold is determined by the SM beta functions~\cite{Buttazzo:2013uya}. We use the SM normalization of the hypercharge coupling $g_1$. The one- and two-loop beta functions of the three gauge couplings are given by
\begin{align}
    (4\pi)^2\beta_{g_1,\rm SM}^{(1)}&=\frac{41}{6}g_1^3 ,
    \qquad (4\pi)^2\beta_{g_2,\rm SM}^{(1)}=-\frac{19}{6}g_2^3 ,
    \qquad (4\pi)^2\beta_{g_3,\rm SM}^{(1)}=-7g_3^3 ,\\
    (4\pi)^4\beta_{g_1,\rm SM}^{(2)}&=g_1^3\left(\frac{199}{18}g_1^2+\frac{9}{2}g_2^2+\frac{44}{3}g_3^2-\frac{17}{6}y_t^2\right) ,\\
    (4\pi)^4\beta_{g_2,\rm SM}^{(2)}&=g_2^3\left(\frac{3}{2}g_1^2+\frac{35}{6}g_2^2+12g_3^2-\frac{3}{2}y_t^2\right) ,\\
    (4\pi)^4\beta_{g_3,\rm SM}^{(2)}&=g_3^3\left(\frac{11}{6}g_1^2+\frac{9}{2}g_2^2-26g_3^2-2y_t^2\right) .
\end{align}
For the top Yukawa coupling, we have
\begin{align}
    (4\pi)^2\beta_{y_t,\rm SM}^{(1)}
    =&\,y_t\left(-\frac{17}{12}g_1^2-\frac{9}{4}g_2^2-8g_3^2+\frac{9}{2}y_t^2\right) ,\\
    (4\pi)^4\beta_{y_t,\rm SM}^{(2)}
    =&\,y_t\Bigg[\frac{1187}{216}g_1^4-\frac{23}{4}g_2^4-108g_3^4+36g_3^2y_t^2-12y_t^4-12y_t^2\lambda+6\lambda^2
    \nonumber\\
    &+g_1^2\left(-\frac{3}{4}g_2^2+\frac{19}{9}g_3^2+\frac{131}{16}y_t^2\right) +g_2^2\left(9g_3^2+\frac{225}{16}y_t^2\right)\Bigg] .
\end{align}
The corresponding beta functions of the Higgs quartic coupling are
\begin{align}
    (4\pi)^2\beta_{\lambda,\rm SM}^{(1)} =&\,24\lambda^2+\left(12y_t^2-3g_1^2-9g_2^2\right)\lambda-6y_t^4  +\frac{3}{8}g_1^4+\frac{3}{4}g_1^2g_2^2+\frac{9}{8}g_2^4 ,\\
    (4\pi)^4\beta_{\lambda,\rm SM}^{(2)} =&-312\lambda^3-144y_t^2\lambda^2-3y_t^4\lambda+30y_t^6-\frac{379}{48}g_1^6+\frac{305}{16}g_2^6 +g_2^4\left(-\frac{9}{4}y_t^2-\frac{73}{8}\lambda\right)
    \nonumber\\
    &+g_1^4\left(-\frac{559}{48}g_2^2-\frac{19}{4}y_t^2+\frac{629}{24}\lambda\right) +g_3^2\left(-32y_t^4+80y_t^2\lambda\right)
    \nonumber\\
    &+g_2^2\left(\frac{45}{2}y_t^2\lambda+108\lambda^2\right)
    \nonumber\\
    &+g_1^2\left[-\frac{289}{48}g_2^4-\frac{8}{3}y_t^4+\frac{85}{6}y_t^2\lambda +36\lambda^2+g_2^2\left(\frac{21}{2}y_t^2+\frac{39}{4}\lambda\right)\right] .
\end{align}
As boundary conditions for the RG evolution, we use the following values of the SM couplings at the top pole mass $M_t=173.10\,{\rm GeV}$,
\begin{align}
    g_1(M_t)&=0.349946 ,\qquad g_2(M_t)=0.652825 ,\qquad g_3(M_t)=1.1650 ,\\
    y_t(M_t)&=0.9373 ,\qquad \lambda(M_t)=0.12987 .
\end{align}

\subsection{Fermion}

Above the fermion mass threshold $M_\Psi$, we denote the additional contribution of the fermion to the SM beta functions by $\Delta_\Psi\beta_p^{(n)}\equiv\beta_{p,\Psi}^{(n)}-\beta_{p,\rm SM}^{(n)}$, with both terms evaluated for the same values of the couplings. For discussions of the RG evolution and threshold corrections in models with heavy neutral leptons, see for instance Refs.~\cite{Khoury:2021zao,Chauhan:2023pur,Enguita:2025ybx}. At one-loop order, the new Yukawa interaction modifies the RG evolution of the Higgs quartic and the top Yukawa coupling according to
\begin{align}
    (4\pi)^2\Delta_\Psi\beta_\lambda^{(1)}&=4\lambda y_\Psi^2-2y_\Psi^4 ,\\
    (4\pi)^2\Delta_\Psi\beta_{y_t}^{(1)}&=y_t y_\Psi^2 ,\\
    \Delta_\Psi\beta_{g_i}^{(1)}&=0 ,\qquad i=1,2,3 .
\end{align}
At two-loop order, the new Yukawa interaction furthermore contributes to the beta functions of the electroweak gauge couplings. In particular, we have
\begin{align}
    (4\pi)^4\Delta_\Psi\beta_\lambda^{(2)}
    =&\,10y_\Psi^6-\lambda y_\Psi^4-48\lambda^2y_\Psi^2
    \nonumber\\
    &+y_\Psi^2\left[-\frac{1}{4}g_1^4-\frac{1}{2}g_1^2g_2^2-\frac{3}{4}g_2^4  +\left(\frac{5}{2}g_1^2+\frac{15}{2}g_2^2\right)\lambda\right] ,\\
    (4\pi)^4\Delta_\Psi\beta_{y_t}^{(2)}
    =&\,y_t y_\Psi^2\left(\frac{5}{8}g_1^2+\frac{15}{8}g_2^2-\frac{9}{4}y_t^2-\frac{9}{4}y_\Psi^2\right) ,\\
    (4\pi)^4\Delta_\Psi\beta_{g_1}^{(2)}=&-\frac{1}{2}g_1^3y_\Psi^2 , \qquad (4\pi)^4\Delta_\Psi\beta_{g_2}^{(2)}=-\frac{1}{2}g_2^3y_\Psi^2 ,\\
    \Delta_\Psi\beta_{g_3}^{(2)}=&\,0 .
\end{align}
The RG evolution of $y_\Psi$ itself is determined by
\begin{align}
    (4\pi)^2\beta_{y_\Psi,\Psi}^{(1)}
    =&\,y_\Psi\left(-\frac{3}{4}g_1^2-\frac{9}{4}g_2^2+3y_t^2+\frac{5}{2}y_\Psi^2\right) ,\\
    (4\pi)^4\beta_{y_\Psi,\Psi}^{(2)} =&\,y_\Psi\Bigg[\frac{35}{24}g_1^4-\frac{23}{4}g_2^4+20g_3^2y_t^2 -\frac{27}{4}y_t^4-\frac{27}{4}y_t^2y_\Psi^2-3y_\Psi^4  -12y_\Psi^2\lambda+6\lambda^2
    \nonumber\\
    &+g_1^2\left(-\frac{9}{4}g_2^2+\frac{85}{24}y_t^2+\frac{103}{16}y_\Psi^2\right)  +g_2^2\left(\frac{45}{8}y_t^2+\frac{165}{16}y_\Psi^2\right) \Bigg] .
    \end{align}
At $\mu=M_\Psi$, the one-loop matching conditions are
\begin{align}
    \lambda(M_\Psi^+)&=\lambda(M_\Psi^-)\left(1+\frac{y_\Psi^2(M_\Psi)}{(4\pi)^2}\right) ,
    \label{eq:matching_lambda_fermion}\\
    y_t(M_\Psi^+)&=y_t(M_\Psi^-)\left(1+\frac{y_\Psi^2(M_\Psi)}{4(4\pi)^2}\right) ,
    \label{eq:matching_yt_fermion}\\
    g_i(M_\Psi^+)&=g_i(M_\Psi^-) , \qquad i=1,2,3 .
    \label{eq:matching_g_fermion}
\end{align}
The value of $y_\Psi(M_\Psi)$ is a free parameter of the model.

\subsection{Fermion and scalar}

For the real scalar singlet considered in Sec.~\ref{sec:Fermion_Scalar_Example}, we assume the hierarchy $M_\Psi<M_S$. Between the two mass thresholds, the RG evolution is thus determined by the beta functions of the fermion model. At $\mu>M_S$, we denote the additional contributions to these beta functions due to the portal interaction by $\Delta_S\beta_p^{(n)}\equiv\beta_{p,\Psi S}^{(n)}-\beta_{p,\Psi}^{(n)}$. At one-loop order, only the beta function of the Higgs quartic is modified~\cite{Hiller:2024SMstability},
\begin{align}
    (4\pi)^2\Delta_S\beta_\lambda^{(1)}=\frac{\kappa^2}{2} .
\end{align}
At two-loop order, the scalar furthermore contributes to the beta functions of both Yukawa couplings,
\begin{align}
    (4\pi)^4\Delta_S\beta_\lambda^{(2)}&=-2\kappa^3-5\lambda\kappa^2 ,\\
    (4\pi)^4\Delta_S\beta_{y_t}^{(2)}&=\frac{1}{4}y_t\kappa^2 , \qquad (4\pi)^4\Delta_S\beta_{y_\Psi}^{(2)}=\frac{1}{4}y_\Psi\kappa^2 .
\end{align}
All other contributions $\Delta_S\beta_p^{(n)}$ vanish through two-loop order. The RG evolution of the portal coupling is determined by
\begin{align}
    (4\pi)^2\beta_\kappa^{(1)} =&\,\kappa\left(-\frac{3}{2}g_1^2-\frac{9}{2}g_2^2+4\kappa+12\lambda+6y_t^2+2y_\Psi^2+6\lambda_S\right) ,\\
    (4\pi)^4\beta_\kappa^{(2)} =&\,\kappa\Bigg[\frac{557}{48}g_1^4-\frac{145}{16}g_2^4+40g_3^2y_t^2-\frac{21}{2}\kappa^2 -\left(72y_t^2+24y_\Psi^2+72\kappa\right)\lambda-60\lambda^2 \nonumber\\
    &+g_1^2\left(\frac{15}{8}g_2^2+\frac{85}{12}y_t^2+\frac{5}{4}y_\Psi^2+\kappa+24\lambda\right) +g_2^2\left(\frac{45}{4}y_t^2+\frac{15}{4}y_\Psi^2+3\kappa+72\lambda\right)
    \nonumber\\
    &-\kappa\left(12y_t^2+4y_\Psi^2+36\lambda_S\right)-\frac{27}{2}y_t^4-\frac{9}{2}y_\Psi^4-30\lambda_S^2\Bigg] .
\end{align}
For the singlet quartic coupling, we have
\begin{align}
    (4\pi)^2\beta_{\lambda_S}^{(1)} =&\,2\kappa^2+18\lambda_S^2 ,\\
    (4\pi)^4\beta_{\lambda_S}^{(2)} =&\,\kappa^2\left(4g_1^2+12g_2^2-8\kappa-12y_t^2-4y_\Psi^2-20\lambda_S\right)-204\lambda_S^3 .
\end{align}

At the fermion mass threshold, we employ the same matching conditions as in the fermion model, given in Eqs.~\eqref{eq:matching_lambda_fermion}--\eqref{eq:matching_g_fermion}.

Since the real scalar is assumed not to develop a nonvanishing expectation value, integrating it out at tree level leaves the Higgs quartic coupling unchanged. As shown in Appendix~\ref{sec:bound_scale_dependence}, the one-loop scalar contribution to the quartic term vanishes at $\mu=M_S$. The matching conditions used in our analysis are
\begin{align}
    p(M_S^+)=p(M_S^-) , \qquad p\in\{\lambda,y_t,y_\Psi,g_1,g_2,g_3\} .
\end{align}
The values of $\kappa(M_S)$ and $\lambda_S(M_S)$ are free parameters of the model.

\bibliographystyle{JHEP}
\bibliography{refs}

@article{Buttazzo:2013uya,
    author = "Buttazzo, Dario and Degrassi, Giuseppe and Giardino, Pier Paolo and Giudice, Gian F. and Sala, Filippo and Salvio, Alberto and Strumia, Alessandro",
    title = "{Investigating the near-criticality of the Higgs boson}",
    eprint = "1307.3536",
    archivePrefix = "arXiv",
    primaryClass = "hep-ph",
    reportNumber = "CERN-PH-TH-2013-166, FTUAM-13-20, IFT-UAM-CSIC-13-081, IFUP-TH",
    doi = "10.1007/JHEP12(2013)089",
    journal = "JHEP",
    volume = "12",
    pages = "089",
    year = "2013"
}

@article{Khoury:2019yoo,
    author = "Khoury, Justin and Parrikar, Onkar",
    title = "{Search Optimization, Funnel Topography, and Dynamical Criticality on the String Landscape}",
    eprint = "1907.07693",
    archivePrefix = "arXiv",
    primaryClass = "hep-th",
    doi = "10.1088/1475-7516/2019/12/014",
    journal = "JCAP",
    volume = "12",
    pages = "014",
    year = "2019"
}

@article{Giudice:2021viw,
    author = "Giudice, Gian F. and McCullough, Matthew and You, Tevong",
    title = "{Self-organised localisation}",
    eprint = "2105.08617",
    archivePrefix = "arXiv",
    primaryClass = "hep-ph",
    reportNumber = "CERN-TH-2021-077",
    doi = "10.1007/JHEP10(2021)093",
    journal = "JHEP",
    volume = "10",
    pages = "093",
    year = "2021"
}

@article{Benevedes:2025qwt,
    author = "Benevedes, Sean and Ismail, Ameen and Steingasser, Thomas",
    title = "{Gauge hierarchy and metastability from Higgs-driven crunching}",
    eprint = "2502.07876",
    archivePrefix = "arXiv",
    primaryClass = "hep-ph",
    reportNumber = "MIT-CTP/5829",
    doi = "10.1007/JHEP06(2025)228",
    journal = "JHEP",
    volume = "06",
    pages = "228",
    year = "2025"
}

@article{Steingasser:2023ugv,
    author = "Steingasser, Thomas and Kaiser, David I.",
    title = "{Higgs potential criticality beyond the Standard Model}",
    eprint = "2307.10361",
    archivePrefix = "arXiv",
    primaryClass = "hep-ph",
    reportNumber = "MIT-CTP/5581",
    doi = "10.1103/PhysRevD.108.095035",
    journal = "Phys. Rev. D",
    volume = "108",
    number = "9",
    pages = "095035",
    year = "2023"
}

@article{Steingasser:2024hqi,
    author = "Steingasser, Thomas",
    title = "{Higgs criticality in and beyond the SM}",
    eprint = "2405.02415",
    archivePrefix = "arXiv",
    primaryClass = "hep-ph",
    reportNumber = "MIT-CTP/5717",
    doi = "10.22323/1.463.0150",
    journal = "PoS",
    volume = "CORFU2023",
    pages = "150",
    year = "2024"
}

@article{Khoury:2021zao,
    author = "Khoury, Justin and Steingasser, Thomas",
    title = "{Gauge hierarchy from electroweak vacuum metastability}",
    eprint = "2108.09315",
    archivePrefix = "arXiv",
    primaryClass = "hep-ph",
    doi = "10.1103/PhysRevD.105.055031",
    journal = "Phys. Rev. D",
    volume = "105",
    number = "5",
    pages = "055031",
    year = "2022"
}

@article{Benevedes:2024tdq,
    author = "Benevedes, Sean and Steingasser, Thomas and Trifinopoulos, Sokratis",
    title = "{Spontaneous symmetry breaking, gauge hierarchy, and electroweak vacuum metastability}",
    eprint = "2408.10297",
    archivePrefix = "arXiv",
    primaryClass = "hep-ph",
    reportNumber = "MIT-CTP/5750",
    doi = "10.1103/PhysRevD.110.075019",
    journal = "Phys. Rev. D",
    volume = "110",
    number = "7",
    pages = "075019",
    year = "2024"
}

@article{Enguita:2025ybx,
    author = "Enguita, Victor and Gavela, Belen and Steingasser, Thomas",
    title = "{Higgs near-criticality at future colliders}",
    eprint = "2503.03825",
    archivePrefix = "arXiv",
    primaryClass = "hep-ph",
    reportNumber = "MIT-CTP/5768, IFT-UAM/CSIC-25-10",
    doi = "10.1103/PhysRevD.111.115002",
    journal = "Phys. Rev. D",
    volume = "111",
    number = "11",
    pages = "115002",
    year = "2025"
}

@article{Detering:2025nmh,
    author = "Detering, Maximilian and Enguita, Victor and Gavela, Belen and Steingasser, Thomas and You, Tevong",
    title = "{Higgs Criticality and the Metastability Bound: a target for future colliders}",
    eprint = "2503.22787",
    archivePrefix = "arXiv",
    primaryClass = "hep-ph",
    month = "3",
    year = "2025"
}

@article{Markkanen:2018bfx,
    author = "Markkanen, Tommi and Nurmi, Sami and Rajantie, Arttu and Stopyra, Stephen",
    title = "{The 1-loop effective potential for the Standard Model in curved spacetime}",
    eprint = "1804.02020",
    archivePrefix = "arXiv",
    primaryClass = "hep-ph",
    reportNumber = "IMPERIAL/TP/2018/TM/02, IMPERIAL-TP-2018-TM-02",
    doi = "10.1007/JHEP06(2018)040",
    journal = "JHEP",
    volume = "06",
    pages = "040",
    year = "2018"
}

@article{PhysRevD.7.1888,
  title = {Radiative Corrections as the Origin of Spontaneous Symmetry Breaking},
  author = {Coleman, Sidney and Weinberg, Erick},
  journal = {Phys. Rev. D},
  volume = {7},
  issue = {6},
  pages = {1888--1910},
  numpages = {0},
  year = {1973},
  month = {Mar},
  publisher = {American Physical Society},
  doi = {10.1103/PhysRevD.7.1888},
  url = {https://link.aps.org/doi/10.1103/PhysRevD.7.1888}
}

@article{Khoury2021Accessibility,
    author        = {Khoury, Justin},
    title         = {Accessibility Measure for Eternal Inflation:
                     Dynamical Criticality and Higgs Metastability},
    journal       = {JCAP},
    volume        = {06},
    pages         = {009},
    year          = {2021},
    doi           = {10.1088/1475-7516/2021/06/009},
    eprint        = {1912.06706},
    archivePrefix = {arXiv},
    primaryClass  = {hep-th}
}

@article{KartvelishviliKhourySharma2021,
    author        = {Kartvelishvili, Guram and Khoury, Justin and Sharma, Anushrut},
    title         = {The Self-Organized Critical Multiverse},
    journal       = {JCAP},
    volume        = {02},
    pages         = {028},
    year          = {2021},
    doi           = {10.1088/1475-7516/2021/02/028},
    eprint        = {2003.12594},
    archivePrefix = {arXiv},
    primaryClass  = {hep-th}
}

@article{DeteringYou2025,
    author        = {Detering, Maximilian and You, Tevong},
    title         = {Vacuum metastability from Axion-Higgs criticality},
    journal       = {JHEP},
    volume        = {06},
    pages         = {076},
    year          = {2025},
    doi           = {10.1007/JHEP06(2025)076},
    eprint        = {2412.03542},
    archivePrefix = {arXiv},
    primaryClass  = {hep-ph}
}

@article{Andreassen:2014gha,
    author = "Andreassen, Anders and Frost, William and Schwartz, Matthew D.",
    title = "{Consistent Use of the Standard Model Effective Potential}",
    eprint = "1408.0292",
    archivePrefix = "arXiv",
    primaryClass = "hep-ph",
    doi = "10.1103/PhysRevLett.113.241801",
    journal = "Phys. Rev. Lett.",
    volume = "113",
    number = "24",
    pages = "241801",
    year = "2014"
}

@article{Detering:2025lfn,
    author = "Detering, Maximilian and Steingasser, Thomas and You, Tevong",
    title = "{A new connection between WIMP dark matter and the hierarchy problem}",
    eprint = "2512.04158",
    archivePrefix = "arXiv",
    primaryClass = "hep-ph",
    reportNumber = "KCL-PH-43, MIT-CTP/5899, IFT-UAM/CSIC-25-150",
    doi = "10.1007/JHEP05(2026)179",
    journal = "JHEP",
    volume = "05",
    pages = "179",
    year = "2026"
}

@article{Hiller:2024SMstability,
    author = {Hiller, Gudrun and H{\"o}hne, Tim
              and Litim, Daniel F. and Steudtner, Tom},
    title = {Vacuum stability in the {Standard Model} and beyond},
    eprint = {2401.08811},
    archivePrefix = {arXiv},
    primaryClass = {hep-ph},
    doi = {10.1103/PhysRevD.110.115017},
    journal = {Phys. Rev. D},
    volume = {110},
    number = {11},
    pages = {115017},
    year = {2024}
}

@article{Greljo:2026kho,
    author = {Greljo, Admir and Ponce D{\'\i}az, Xavier and Sch{\"o}newei{\ss}, Lia},
    title = "{Flavour Chains at the TeV Edge}",
    eprint = "2611.05464",
    archivePrefix = "arXiv",
    primaryClass = "hep-ph",
    month = "11",
    year = "2026"
}

@article{Galda:2025tqs,
    author = "Galda, Anne Mareike and Neubert, Matthias",
    title = "{Saving or Destroying the Universe with Axion-Like Particles}",
    eprint = "2506.06426",
    archivePrefix = "arXiv",
    primaryClass = "hep-ph",
    reportNumber = "MITP-25-041",
    month = "6",
    year = "2025"
}

@article{Ford:1992rg,
    author = "Ford, C. and Jones, D. R. T. and
              Stephenson, P. W. and Einhorn, M. B.",
    title = "{The effective potential and the
              renormalisation group}",
    eprint = "hep-lat/9210033",
    archivePrefix = "arXiv",
    journal = "Nucl. Phys. B",
    volume = "395",
    pages = "17--34",
    year = "1993",
    doi = "10.1016/0550-3213(93)90206-5"
}

@article{Martin:2001vx,
    author = "Martin, Stephen P.",
    title = "{Two-loop effective potential for a general renormalizable theory and softly broken supersymmetry}",
    eprint = "hep-ph/0111209",
    archivePrefix = "arXiv",
    doi = "10.1103/PhysRevD.65.116003",
    journal = "Phys. Rev. D",
    volume = "65",
    pages = "116003",
    year = "2002"
}

@book{WeinbergQFT2,
    author = "Weinberg, Steven",
    title = "{The Quantum Theory of Fields, Vol. II: Modern Applications}",
    publisher = "Cambridge University Press",
    address = "Cambridge",
    year = "1996",
    doi = "10.1017/CBO9781139644174"
}

@article{Markkanen:2018cosmo,
    author = "Markkanen, Tommi and Rajantie, Arttu and Stopyra, Stephen",
    title = "{Cosmological Aspects of Higgs Vacuum Metastability}",
    eprint = "1809.06923",
    archivePrefix = "arXiv",
    primaryClass = "astro-ph.CO",
    doi = "10.3389/fspas.2018.00040",
    journal = "Front. Astron. Space Sci.",
    volume = "5",
    pages = "40",
    year = "2018"
}

@article{Mantziris:2022starobinsky,
    author = "Mantziris, Andreas and Markkanen, Tommi and Rajantie, Arttu",
    title = "{The effective Higgs potential and vacuum decay in Starobinsky inflation}",
    eprint = "2207.00696",
    archivePrefix = "arXiv",
    primaryClass = "astro-ph.CO",
    doi = "10.1088/1475-7516/2022/10/073",
    journal = "JCAP",
    volume = "10",
    pages = "073",
    year = "2022"
}

@article{UrquiaCalderon:2024unitarity,
    author = {Urqu{\'i}a-Calder{\'o}n, Kevin A. and
              Timiryasov, Inar and Ruchayskiy, Oleg},
    title = {Tree-level unitarity constraints on heavy neutral leptons},
    eprint = {2409.13412},
    archivePrefix = {arXiv},
    primaryClass = {hep-ph},
    doi = {10.1007/JHEP07(2025)022},
    journal = {JHEP},
    volume = {07},
    pages = {022},
    year = {2025}
}

@article{Batell:2017cmf,
    author = "Batell, Brian and Han, Tao and McKeen, David and Shams Es Haghi, Barmak",
    title = "{Thermal Dark Matter Through the Dirac Neutrino Portal}",
    eprint = "1709.07001",
    archivePrefix = "arXiv",
    primaryClass = "hep-ph",
    reportNumber = "PITT-PACC-1710",
    doi = "10.1103/PhysRevD.97.075016",
    journal = "Phys. Rev. D",
    volume = "97",
    number = "7",
    pages = "075016",
    year = "2018"
}

@article{Chauhan:2023pur,
    author = "Chauhan, Garv and Steingasser, Thomas",
    title = "{Gravity-improved metastability bounds for the Type-I seesaw mechanism}",
    eprint = "2304.08542",
    archivePrefix = "arXiv",
    primaryClass = "hep-ph",
    reportNumber = "MIT-CTP/5520",
    doi = "10.1007/JHEP09(2023)151",
    journal = "JHEP",
    volume = "09",
    pages = "151",
    year = "2023"
}

\end{document}